\documentclass[11pt,a4paper]{article}
\usepackage{amsmath,amsfonts,amssymb,amsthm,mathtools,bm}
\usepackage{authblk}
\usepackage{graphicx}
\usepackage[qm]{qcircuit}
\usepackage[top=25mm,bottom=20mm,left=25mm,right=20mm]{geometry}
\usepackage{indentfirst,caption}
\usepackage{cite}
\usepackage[bookmarks,bookmarksnumbered,colorlinks,citecolor=blue,linkcolor=red,urlcolor=blue,hyperindex,linktocpage=true]{hyperref}
\usepackage{microtype}
\usepackage{xcolor}
\newcommand{\ket}[1]{|#1\rangle}
\newcommand{\bra}[1]{\langle#1|}

\newcommand{\ketbra}[2]{|#1\rangle\langle#2|}
\newcommand{\bb}{\boldsymbol}
\def\d{\mathrm{d}}
\def\e{\mathrm{e}}
\def\i{\mathrm{i}}

\DeclareMathOperator{\diag}{diag}
\newtheorem{theorem}{Theorem}[section]
\newtheorem{lemma}{Lemma}[section]

\newtheorem{definition}{Definition}[section]
\newtheorem{assumption}{Assumption}[section]
\theoremstyle{remark}
\newtheorem{remark}{Remark}[section]
\newtheorem*{remark*}{Remark}
\numberwithin{equation}{section}

\begin{document}

\title{\bfseries A Taylor-based quantum solver for linear differential equations with optimal query scaling in precision
}

\author[1,2,3]{Xiaojing Dong\thanks{dongxiaojing99@xtu.edu.cn}}
\author[1,2,3]{Yizhe Peng\thanks{pengyizhe@smail.xtu.edu.cn}}
\author[1,2,3]{Yue Yu\thanks{terenceyuyue@xtu.edu.cn} }

\affil[1]{School of Mathematics and Computational Science, Xiangtan University, Xiangtan, Hunan 411105, China}
\affil[2]{Hunan Research Center of the Basic Discipline Fundamental Algorithmic Theory and Novel Computational Methods, Xiangtan, Hunan 411105, China}
\affil[3]{National Center for Applied Mathematics in Hunan, Xiangtan, Hunan 411105, China}

%\date{}
\maketitle

\begin{abstract}
We revisit the quantum algorithm of Berry, Childs, Ostrander, and Wang (BCOW) for linear ordinary differential equations of the form $\bb x'(t)=A\bb x(t)+\bb b$, where $A$ is an arbitrary time-independent matrix and $\bb b$ is constant. Rescaling the auxiliary variables in the BCOW linear system removes the Taylor order from the condition-number bound without changing the approximation at any time step. Let $C(A)$ and $g$ be known constant-factor upper bounds on $\sup_{0\le t\le T}\|\e^{At}\|$ and $(\|\bb x(0)\|+T\|\bb b\|)/\|\bb x(T)\|$, respectively. The analysis assumes access to a quantum linear systems algorithm that is simultaneously query-optimal for the matrix and the right-hand side. Under this assumption, our algorithm prepares the normalized solution at time $T$ with error at most $\epsilon$ and constant success probability. It uses $\mathcal O(C(A)^2g\alpha_AT\log(1/\epsilon))$ queries to a block-encoding of $A$ with normalization $\alpha_A$ and $\mathcal O(C(A)g)$ queries to each state-preparation oracle. The matrix-query bound is linear in $\log(1/\epsilon)$, and both state-preparation query bounds are independent of $\epsilon$. These bounds establish that our Taylor-expansion-based algorithm achieves optimal precision dependence in query complexity.
\end{abstract}

\section{Introduction}\label{sec:introduction}

Quantum computing is an increasingly prominent computational paradigm that has garnered significant attention, primarily due to the discovery of quantum algorithms offering exponential acceleration over the best-known classical methods. In recent years, numerous quantum algorithms for scientific computing have been proposed. One fundamental problem is the development of solvers for the linear system of ordinary differential equations (ODEs) of the form
\begin{equation}\label{eq:ode}
\begin{cases}
\dfrac{\d\bb{x}(t)}{\d t}=A\bb{x}(t)+\bb{b},\qquad 0<t<T,\\
\bb{x}(0)=\bb{x}_{\rm in},
\end{cases}
\end{equation}
where $A\in\mathbb C^{N\times N}$ is an arbitrary time-independent matrix, $\bb b\in\mathbb C^N$ is constant, and $N=2^n$.  For any nonzero vector $\bb v$, write $\ket{\bb v}=\bb v/\|\bb v\|$. Given a block-encoding of $A$ and a state-preparation oracle for each nonzero input vector $\bb x_{\rm in}$ and $\bb b$, our goal is to prepare a state $\ket{\bb{x}_T}$ satisfying
\begin{equation}\label{eq:intro-state-error}
\bigl\|\ket{\bb{x}_T}-\ket{\bb{x}(T)}\bigr\|\le\epsilon.
\end{equation}
The design of quantum algorithms for this task has been a subject of extensive discussion in the past few years and continues to draw significant attention today.

The first quantum algorithm for \eqref{eq:ode} with query complexity polylogarithmic in $1/\epsilon$ was proposed by Berry, Childs, Ostrander, and Wang (BCOW)~\cite{BerryChilds2017ODE}. This exponential improvement in the dependence on precision stems from the choice of time discretization. An earlier approach~\cite{Berry2014Highorder} combined a linear multistep method with a quantum linear systems algorithm (QLSA)~\cite{HHL2009}. At fixed order, the number of time steps grows polynomially in $1/\epsilon$, so the overall cost retains a polynomial dependence on $1/\epsilon$ even with a high-precision QLSA~\cite{Childs2017QLSA}. The BCOW algorithm encodes each term of a truncated Taylor expansion as a separate unknown in the linear system. Since the Taylor remainder decays factorially with the order $k$, one can achieve the desired accuracy by increasing $k$ at a fixed step size.

The original BCOW query bound depends on the condition number $\kappa_V=\|V\|\|V^{-1}\|$ of the eigenvector matrix in a diagonalization $A=VDV^{-1}$. The modified linear system in Ref.~\cite{KroviODE} eliminates intermediate Taylor variables within each time step and leads to a bound in terms of $\sup_{0\le t\le T}\|\e^{At}\|$ that also applies to nondiagonalizable matrices. We denote a known constant-factor upper bound on this quantity by $C(A)$, as in \eqref{eq:exponential-growth}. We subsequently showed~\cite{dong2024investigation} that the original BCOW algorithm admits the same dependence on $C(A)$. The key observation was that diagonalization enters only the estimates of the solution error and the condition number of the linear system. We derived both estimates directly from bounds on the propagator, without modifying the algorithm.

The bound on the condition number $\kappa$ of the BCOW linear system still grows linearly with the Taylor order $k$. Even with a QLSA that uses $\mathcal O(\kappa\log(1/\epsilon))$ matrix queries~\cite{Costa2021QLSA}, the resulting matrix-query bound for the ODE solver contains a factor of $k\log(1/\epsilon)$~\cite[Eq.~(55)]{Dong2025Pade}. For fixed problem parameters, the usual choice $k=\Theta(\log(1/\epsilon)/\log\log(1/\epsilon))$ makes this factor nearly quadratic in $\log(1/\epsilon)$.

For time-independent coefficients, the formulation in Ref.~\cite{BerryCosta2024timeODE} uses one block row per time step by directly block-encoding the truncated Taylor polynomial for the one-step propagator. Another approach~\cite{Dong2025Pade} combines a diagonal Pad\'e approximation with block-row scaling to reduce the precision factor in the matrix-query bound to $\widetilde{\mathcal O}(\log^{3/2}(1/\epsilon))$.

A second class of quantum ODE solvers uses Hamiltonian simulation. Schr\"odingerization~\cite{JLY22SchrShort,JLY22SchrLong} introduces an auxiliary variable $p$ through a warped phase transformation. A Fourier transform in $p$ then yields a family of Schr\"odinger equations. In the original formulation, the cusp of the initial profile $\e^{-|p|}$ at $p=0$ limits the rate of Fourier convergence. Smoother profiles were introduced in Ref.~\cite{JLM2025Inhom} to achieve higher-order convergence. The same work analyzed solution recovery for inhomogeneous equations. For homogeneous dissipative systems with time-independent coefficients, Gaussian smoothing yields a matrix-query bound linear in $\log(1/\epsilon)$~\cite{JLMPY2025schr}.

The linear combination of Hamiltonian simulation (LCHS) method~\cite{ALL2023LCH} expresses the nonunitary propagator as a weighted integral of unitary propagators. The original Cauchy kernel decays quadratically, leading to an integration cutoff of order $1/\epsilon$. For time-independent homogeneous dissipative systems, faster-decaying kernels~\cite{ACL2023LCH2} reduce the precision factor in the matrix-query bound to $\mathcal O(\log^{1/\beta}(1/\epsilon))$ for any fixed $0<\beta<1$. An approximate integral representation~\cite{low2025optimal} further reduces this factor to $\mathcal O(\log(1/\epsilon))$. In this setting, both Schr\"odingerization and LCHS use $\mathcal O(\|\bb x_{\rm in}\|/\|\bb x(T)\|)$ queries to the initial-state oracle, matching the worst-case lower bound at constant error~\cite{An2022forwarding}.

Other approaches include quantum spectral methods~\cite{ChildsLiu2020Spectral}, time marching~\cite{Fang2023TimeMarching}, and contour-based matrix decomposition~\cite{wang2025quantum}.

In this paper, we revisit the BCOW algorithm to obtain a matrix-query bound linear in $\log(1/\epsilon)$ for a general time-independent matrix $A$ and a constant source term $\bb b$. We trace the extra factor $k$ in the original bound to the equal weights used to sum the Taylor terms at each time step. Rescaling the auxiliary variables preserves the Taylor approximation and makes the condition-number bound independent of $k$. Scaling the initial equation reduces the cost of state preparation, while weighting copies of the final approximation allows us to recover the final state by direct measurement.

We assume the existence of a QLSA that simultaneously achieves the optimal query bounds for the matrix block-encoding and the oracle that prepares the right-hand side (Assumption~\ref{ass:qlsa}). Under this assumption and the input model of Section~\ref{sec:main-result}, our algorithm prepares a state satisfying \eqref{eq:intro-state-error} with constant probability and flags success. Let $Q_A$, $Q_x$, and $Q_b$ count queries to the block-encoding of $A$ and the state-preparation oracles for $\bb x_{\rm in}$ and $\bb b$, respectively. Theorem~\ref{thm:complexity} gives
\begin{equation}\label{eq:intro-query}
Q_A=\mathcal O\!\biggl(C(A)^2g\alpha_AT\log\frac1\epsilon\biggr),\qquad
Q_x,Q_b=\mathcal O(C(A)g),
\end{equation}
where $\alpha_A$ is the normalization of the block-encoding of $A$ and $g$ is a constant-factor upper bound on $(\|\bb x_{\rm in}\|+T\|\bb b\|)/\|\bb x(T)\|$ as specified in \eqref{eq:source-ratio}.

The matrix-query bound in \eqref{eq:intro-query} is linear in $\log(1/\epsilon)$, and both state-preparation query bounds are independent of $\epsilon$. Thus the reduction preserves the optimal precision dependence of the underlying QLSA~\cite{GaoJiLiu2026QLSA}, even for singular or nondiagonalizable $A$. For dissipative $A$, we may take $C(A)=1$. If in addition $\bb b=\bb0$, the bound on $Q_x$ reduces to $\mathcal O(\|\bb x_{\rm in}\|/\|\bb x(T)\|)$, matching the lower bound discussed above.

The paper is structured as follows. Section~\ref{sec:main-result} states the main result. In Section~\ref{sec:linear-system-construction}, we construct the rescaled linear system and bound the solution error and the condition number. Section~\ref{sec:implementation} presents the algorithm and derives the query and gate bounds. In particular, Section~\ref{sec:solution-growth} shows how an estimate of the maximum solution norm yields a matrix-query bound linear in $C(A)$. Section~\ref{sec:numerical} illustrates the effect of rescaling on the condition number, and Section~\ref{sec:conclusion} concludes the paper.

\paragraph*{Notation.}
Boldface symbols denote column vectors. We use $\|\cdot\|$ for the Euclidean norm of a vector and the induced operator norm of a matrix. For an invertible matrix $M$, its condition number is $\kappa(M)=\|M\|\|M^{-1}\|$. We write $M^\dagger$ for the conjugate transpose of $M$, $I_N$ for the $N\times N$ identity matrix, and $O$ and $\bb0$ for a zero matrix and a zero vector, respectively. For Hermitian matrices $H$ and $K$, $H\preceq K$ means that $K-H$ is positive semidefinite.

The symbol $\otimes$ denotes the tensor product. On an $r$-qubit register, $\ket{j}$ denotes the computational basis state with index $0\le j<2^r$, and $\bra{j}=(\ket{j})^\dagger$. In particular, $\ket{0^r}=\ket{0}^{\otimes r}$. For matrices, $M_1\oplus M_2=\diag(M_1,M_2)$. For column vectors, $\bb u\oplus\bb v$ denotes the vector obtained by stacking $\bb u$ above $\bb v$.

\section{Main result}\label{sec:main-result}

For initial and source vectors, we assume the following state-preparation oracles:
\[
O_x\ket{0^n}=\ket{\bb{x}_{\rm in}},\qquad O_b\ket{0^n}=\ket{\bb b}.
\]
For the coefficient matrix $A$, we assume access to an exact block-encoding of $A$ with the definition given below.

\begin{definition}\label{def:block-encoding}
Let $\alpha_A>0$ satisfy $\alpha_A\ge\|A\|$, and let $U_A$ be unitary on an $m_A$-qubit ancilla register and an $n$-qubit value register. If
\[
(\bra{0^{m_A}}\otimes I_N)U_A(\ket{0^{m_A}}\otimes I_N)=A/\alpha_A,
\]
then $U_A$ is an exact $(\alpha_A,m_A,0)$-block-encoding of $A$.
\end{definition}
For simplicity, we also assume that the input oracles are available in forward, inverse, and controlled forms.
Each application in any of these forms counts as one query to the corresponding oracle, and the query counts for $U_A,O_x,O_b$ are denoted by $Q_A,Q_x,Q_b$.

The Taylor-expansion-based method rewrites the linear differential equation under consideration as a linear algebraic system and solves it using a quantum linear systems algorithm (QLSA). The performance of the chosen QLSA strongly affects our claim regarding the optimality of the query complexities. To our knowledge, most QLSAs cannot achieve optimal query complexity in both the matrix and the vector. However, we have found a recent preprint that claims simultaneous query-optimality in \cite{GaoJiLiu2026QLSA}. Since this result has not yet been accepted, we assume in this paper that such an algorithm exists.

\begin{assumption}\label{ass:qlsa}
Let $B$ be an invertible Hermitian matrix with $\|B\|\le1$ and $\|B^{-1}\|\le\kappa$, where $\kappa\ge2$. Let $\bb f$ be a unit vector and set $s=\|B^{-1}\bb f\|$, so $1\le s\le\kappa$. Assume access to an exact block-encoding of $B$ with normalization factor $1$ and a state-preparation oracle that maps the all-zero state to $\ket{\bb{f}}$. Both oracles are available in forward, inverse, and controlled forms.  A classical estimate $\widehat{s}$ satisfying $s/2\le\widehat{s}\le2s$ is also given.

For $0<\eta<1/2$, we assume that there is a QLSA that prepares an approximation to $\ket{B^{-1}\bb f}$ with error $\eta$, succeeds with constant probability, and flags success, using
\begin{itemize}
\item $\mathcal O\!\bigl(\kappa\log(1/\eta)\bigr)$ queries to the block-encoding of $B$.
\item $\mathcal O(\kappa/s)$ queries to the state-preparation oracle for $\bb f$.
\end{itemize}
\end{assumption}

For the final-state preparation, we assume $\alpha_AT\ge1$, $0<\epsilon\le1/2$, and $\bb x(T)\ne\bb0$. Let $C(A)$ be a known bound satisfying
\begin{equation}\label{eq:exponential-growth}
\sup_{0\le t\le T}\|\e^{At}\|\le C(A)\le c\sup_{0\le t\le T}\|\e^{At}\|
\end{equation}
for an absolute constant $c\ge1$. We are also given the source norms $\|\bb x_{\rm in}\|$ and $\|\bb b\|$ and a classical estimate $g$ satisfying
\begin{equation}\label{eq:source-ratio}
\rho:=\frac{\|\bb x_{\rm in}\|+T\|\bb b\|}{\|\bb x(T)\|}, \qquad \rho\le g\le2\rho.
\end{equation}
Taking $t=0$ in \eqref{eq:exponential-growth} gives $C(A)\ge1$. The variation-of-constants formula yields $\|\bb x(T)\|\le C(A)(\|\bb x_{\rm in}\|+T\|\bb b\|)$. Consequently, $C(A)g\ge1$ even when $g<1$.

We use the QLSA in Assumption \ref{ass:qlsa} to solve the linear system constructed below and then recover the normalized final state of \eqref{eq:ode}. The following theorem bounds the queries to the original input oracles.
\begin{theorem}\label{thm:complexity}
Consider \eqref{eq:ode} under the stated input model and Assumption~\ref{ass:qlsa}. Then there is a quantum algorithm that succeeds with constant probability and flags success. For each input, every successful run returns the same state $\ket{\bb{x}_T}$ satisfying \eqref{eq:intro-state-error}. The query counts for $U_A,O_x,O_b$ satisfy
\begin{equation}\label{eq:final-complexity}
Q_A=\mathcal O\!\biggl(C(A)^2g\alpha_AT\log\frac1\epsilon\biggr),\qquad Q_x,Q_b=\mathcal O(C(A)g).
\end{equation}
\end{theorem}
\begin{proof}
The proof is given in Section~\ref{sec:final-queries}.
\end{proof}

If $A$ is dissipative, i.e., $A+A^\dagger\preceq O$, then $\|\e^{At}\bb v\|$ is nonincreasing in $t$ for every $\bb v$. In this case, we may take $C(A)=1$ in \eqref{eq:final-complexity}.

\section{Taylor expansion-based method}\label{sec:linear-system-construction}

The algorithm in \cite{BerryChilds2017ODE} and its modification in \cite{KroviODE} encode the Taylor expansion of \eqref{eq:ode} in a linear system. For their constructions,  the matrix and state-preparation query bounds depend polylogarithmically on $1/\epsilon$, which is only near-optimal. In this section, we refine the linear system to attain linear dependence.

\subsection{Rescaled linear system}

We reweight the linear system so that its matrix and inverse norms are independent of the Taylor truncation order, its final block can be recovered with constant probability without amplitude amplification, and its right-hand side is scaled to remove the $\epsilon$-dependence from state preparation. Together, these modifications yield the single-logarithm matrix bound and $\mathcal O(g)$ state-preparation bounds in \eqref{eq:final-complexity}.

The exact solution to \eqref{eq:ode} can be written as
\begin{equation}\label{eq:exact-solution}
\bb{x}(t)=\e^{At}\bb{x}_{\rm in}+\int_0^t\e^{A(t-s)}\bb b\,\d s=T(At)\bb{x}_{\rm in}+S(At)\bb b,
\end{equation}
where
\begin{equation}\label{eq:exact-propagators}
T(At)=\e^{At}=\sum_{j=0}^{\infty}\frac{(At)^j}{j!},\qquad S(At)=\int_0^t\e^{As}\,\d s=t\sum_{j=1}^{\infty}\frac{(At)^{j-1}}{j!}.
\end{equation}
We divide $[0,T]$ into $m$ steps of length $h=T/m$. For an integer $k\ge1$, we truncate the Taylor series for $T(Ah)$ and $S(Ah)$ to obtain
\begin{equation}\label{eq:taylor-polynomials}
T_k(Ah)=\sum_{j=0}^k\frac{(Ah)^j}{j!},\qquad S_k(Ah)=h\sum_{j=1}^k\frac{(Ah)^{j-1}}{j!}.
\end{equation}

Let $\bb{x}_{i,0}$ approximate $\bb{x}(ih)$ for $0\le i\le m$, with $\bb{x}_{0,0}=\bb{x}_{\rm in}$. The Taylor approximation at time $h$ is
\[
\bb{x}_{1,0}=T_k(Ah)\bb{x}_{0,0}+S_k(Ah)\bb b=\bb{x}_{0,0}+\sum_{j=1}^k\frac{(Ah)^{j-1}}{j!}\bigl(Ah\,\bb{x}_{0,0}+h\bb b\bigr).
\]
To keep the norm of the map from the auxiliary vectors to the next time-step approximation bounded independently of $k$, we encode the Taylor terms in rescaled auxiliary vectors $\bb{x}_{0,j}$, $1\le j\le k$, defined by
\begin{equation}\label{eq:weighted-taylor-recurrence}
\bb{x}_{0,1}=2Ah\,\bb{x}_{0,0}+2h\bb b,\qquad \bb{x}_{0,j}=\frac{2Ah}{j}\bb{x}_{0,j-1},\qquad 2\le j\le k.
\end{equation}
Iterating the recurrence gives
\[
\bb{x}_{0,j}=\frac{(2Ah)^{j-1}}{j!}\,\bb{x}_{0,1}
=2^j\frac{(Ah)^{j-1}}{j!}\bigl(Ah\,\bb{x}_{0,0}+h\bb b\bigr),\qquad 1\le j\le k.
\]
It follows that $\bb{x}_{1,0}=\sum_{j=0}^k2^{-j}\bb{x}_{0,j}$, with $\sum_{j=0}^k4^{-j}\le4/3$. For $k\ge4$, the equations for the first step take the form
\begin{equation}\label{eq:geometric-recursion}
\begin{bmatrix} I_N&&&&&\\ -2Ah&I_N&&&&\\ &-2Ah/2&I_N&&&\\ &&\ddots&\ddots&&\\ &&&-2Ah/k&I_N&\\ -I_N&-I_N/2&-I_N/4&\cdots&-I_N/2^k&I_N \end{bmatrix}\begin{bmatrix} \bb{x}_{0,0}\\ \bb{x}_{0,1}\\ \bb{x}_{0,2}\\ \vdots\\ \bb{x}_{0,k}\\ \bb{x}_{1,0} \end{bmatrix}=\begin{bmatrix} \bb{x}_{\rm in}\\ 2h\bb b\\ \bb{0}\\ \vdots\\ \bb{0}\\ \bb{0} \end{bmatrix}.
\end{equation}
When assembling the full system, we scale the initial equation by $m^{-1/2}$ so that the initial data and forcing terms have the same dependence on $m$ in the norm of the full right-hand side. We apply this scaling only once, to the first block row of \eqref{eq:geometric-recursion}.

At each step $0\le i<m$, the recurrence \eqref{eq:weighted-taylor-recurrence} starts from $\bb{x}_{i,0}$ and gives
\begin{equation}\label{eq:geometric-coordinate}
\bb{x}_{i,j}=\frac{2^j(Ah)^{j-1}}{j!}\bigl(Ah\,\bb{x}_{i,0}+h\bb b\bigr),\qquad 1\le j\le k.
\end{equation}
We advance to time $(i+1)h$ by
\begin{equation}\label{eq:rescaled-connection}
\bb{x}_{i+1,0}=\sum_{j=0}^k2^{-j}\bb{x}_{i,j}.
\end{equation}
Substituting \eqref{eq:geometric-coordinate} into \eqref{eq:rescaled-connection} and using \eqref{eq:taylor-polynomials} gives
\begin{align}
\bb{x}_{i+1,0}&=\bb{x}_{i,0}+\sum_{j=1}^k\frac{(Ah)^{j-1}}{j!}\bigl(Ah\,\bb{x}_{i,0}+h\bb b\bigr) \nonumber\\
&=T_k(Ah)\bb{x}_{i,0}+S_k(Ah)\bb b,\qquad 0\le i<m.\label{eq:taylor-step}
\end{align}
Thus the rescaling leaves the Taylor approximation and its truncation error unchanged at every time node.

To increase the probability of recovering the final state, we append $L\ge1$ weighted copies of $\bb{x}_{m,0}$, defined by
\begin{equation}\label{eq:gain-chain}
\bb{x}_{m,\ell}=2\bb{x}_{m,\ell-1}=2^\ell\bb{x}_{m,0}, \qquad 1\le\ell\le L.
\end{equation}
When $\bb{x}_{m,0}\ne\bb{0}$, each copy represents the same normalized state $\ket{\bb{x}_{m,0}}$. Given $\bb{x}_{m,0}$ from the last time step, these equations read
\[
\begin{bmatrix} I_N&&&\\ -2I_N&I_N&&\\ &\ddots&\ddots&\\ &&-2I_N&I_N \end{bmatrix}\begin{bmatrix} \bb{x}_{m,0}\\ \bb{x}_{m,1}\\ \vdots\\ \bb{x}_{m,L} \end{bmatrix}=\begin{bmatrix} \bb{x}_{m,0}\\ \bb{0}\\ \vdots\\ \bb{0} \end{bmatrix}.
\]

Stacking the vectors in chronological order gives
\[
\bb X=[\bb{x}_{0,0};\cdots;\bb{x}_{0,k};\cdots; \bb{x}_{m-1,0};\cdots;\bb{x}_{m-1,k}; \bb{x}_{m,0};\cdots;\bb{x}_{m,L}].
\]
Here semicolons denote vertical concatenation. The vector $\bb X$ contains $d+1$ blocks of dimension $N$, where $d=m(k+1)+L$. We number the blocks from zero. The index of $\bb{x}_{i,j}$ is $i(k+1)+j$ for $0\le i<m$, and the index of $\bb{x}_{m,\ell}$ is $m(k+1)+\ell$. The full linear system is
\begin{equation}\label{eq:encoded-system}
C\bb X=\bb F.
\end{equation}
Before scaling the initial equation, the coefficient matrix is
\begin{align}\label{eq:coefficient-matrix}
C_{m,k,L}(Ah) ={}&I_{(d+1)N}-\sum_{i=0}^{m-1}\sum_{j=1}^k \ket{i(k+1)+j}\bra{i(k+1)+j-1}\otimes\frac{2Ah}{j}\nonumber\\ &-\sum_{i=0}^{m-1}\sum_{j=0}^k2^{-j} \ket{(i+1)(k+1)}\bra{i(k+1)+j}\otimes I_N\nonumber\\ &-2\sum_{\ell=d-L+1}^{d}\ket\ell\bra{\ell-1}\otimes I_N.
\end{align}
Scaling the initial equation changes only the first diagonal block of $C_{m,k,L}(Ah)$, giving
\begin{equation}\label{eq:initial-row-scaling}
C=C_{m,k,L}(Ah)+(m^{-1/2}-1)(\ket0\bra0\otimes I_N).
\end{equation}
The forcing term remains $2h\bb b$ at each time step. Thus the right-hand side is
\begin{equation}\label{eq:source-vector}
\bb F=m^{-1/2}\ket0\otimes\bb{x}_{\rm in}+2h\sum_{i=0}^{m-1}\ket{i(k+1)+1}\otimes\bb b.
\end{equation}
Since $C$ is block lower triangular with nonsingular diagonal blocks, it is invertible.

The $m$ copies of $2h\bb b$ have distinct index labels, all orthogonal to $\ket0$. Their combined norm is $2h\sqrt m\,\|\bb b\|=2T\|\bb b\|/\sqrt m$. Both contributions to $\|\bb F\|$ therefore scale as $m^{-1/2}$ for fixed $T$, and
\begin{equation}\label{eq:scaled-source-norm}
\|\bb F\|^2=\frac{\|\bb x_{\rm in}\|^2}{m}+4mh^2\|\bb b\|^2=\frac{\|\bb x_{\rm in}\|^2+4T^2\|\bb b\|^2}{m}.
\end{equation}
Since $\bb{x}(T)\ne\bb{0}$, \eqref{eq:exact-solution} implies that at least one input vector is nonzero. Hence $\|\bb F\|>0$.

\begin{remark}\label{rem:comparison-bcow}
The linear system in \cite{BerryChilds2017ODE} uses unit weights in the sum between consecutive time steps, equally weighted copies of the final approximation, and an unscaled initial block row. Our system instead uses weights $2^{-j}$ in \eqref{eq:rescaled-connection}, weights $2^\ell$ for the appended copies in \eqref{eq:gain-chain}, and the $m^{-1/2}$ initial-row scaling in \eqref{eq:initial-row-scaling}, while preserving the Taylor discretization.
\end{remark}

\subsection{Solution error}\label{sec:solution-error}

At $t_i=ih$, write $\bb{x}_{i,h}=\bb{x}(ih)$ for the exact solution and $\bb{x}_{i,0}$ for the Taylor approximation. By \eqref{eq:exact-solution} and \eqref{eq:taylor-step},
\[
\begin{aligned}
\bb{x}_{i+1,h}&=T(Ah)\bb{x}_{i,h}+S(Ah)\bb{b},\\
\bb{x}_{i+1,0}&=T_k(Ah)\bb{x}_{i,0}+S_k(Ah)\bb{b},
\end{aligned}
\qquad 0\le i<m,
\]
with $\bb{x}_{0,h}=\bb{x}_{0,0}=\bb{x}_{\rm in}$.

Fix $1\le i\le m$ and set $t=t_i$. Iterating the first recurrence gives
\[
\begin{aligned}
\bb{x}(t)&=\bb{x}_{i,h}=T(Ah)\bb{x}_{i-1,h}+S(Ah)\bb{b}\\
&=T^i(Ah)\bb{x}_{\rm in}+\sum_{j=0}^{i-1}T^j(Ah)S(Ah)\bb{b}
=:\bb{x}^0(t)+\bb{x}^b(t).
\end{aligned}
\]
The semigroup property of the exponential and a change of variables in each integral give
\[
\bb{x}^0(t)=T^i(Ah)\bb{x}_{\rm in}=\e^{At}\bb{x}_{\rm in}=T(At)\bb{x}_{\rm in},
\]
\[
\bb{x}^b(t)
=\sum_{j=0}^{i-1}\e^{Ajh}\int_0^h\e^{A\tau}\,\d\tau\,\bb{b}
=\sum_{j=0}^{i-1}\int_{jh}^{(j+1)h}\e^{As}\,\d s\,\bb{b}
=\int_0^t\e^{As}\,\d s\,\bb{b}=S(At)\bb{b}.
\]
Thus $\bb{x}^0(t)$ solves \eqref{eq:ode} with zero forcing, and $\bb{x}^b(t)$ solves it with zero initial data.

Iterating the second recurrence gives the corresponding decomposition of the Taylor approximation
\[
\tilde{\bb{x}}(t)=\bb{x}_{i,0}
=T_k^i(Ah)\bb{x}_{\rm in}+\sum_{j=0}^{i-1}T_k^j(Ah)S_k(Ah)\bb{b}
=:\tilde{\bb{x}}^0(t)+\tilde{\bb{x}}^b(t),
\]
where
\[
\begin{alignedat}{2}
\tilde{\bb{x}}^0(t)&=\tilde{T}(At)\bb{x}_{\rm in},&\qquad
\tilde{T}(At)&=T_k^i(Ah),\\
\tilde{\bb{x}}^b(t)&=\tilde{S}(At)\bb{b},&
\tilde{S}(At)&=\sum_{j=0}^{i-1}T_k^j(Ah)S_k(Ah).
\end{alignedat}
\]

\begin{theorem}\label{thm:solution-error}
Let $h=T/m$ satisfy $\|Ah\|\le1$, and suppose that $\bb{x}(T)\ne\bb{0}$. For $0<\delta<1$, let the truncation order $k$ satisfy
\begin{equation}\label{eq:general-order-condition}
(k+1)!\ge\frac{2m\e^3}{\delta}
\biggl(1+\frac{h\|\bb{b}\|}{\|\bb{x}(T)\|}\biggr).
\end{equation}
Then the approximate solution $\tilde{\bb{x}}(T)=\bb{x}_{m,0}$ satisfies
\begin{equation}\label{eq:taylor-vector-error}
\|\bb{x}(T)-\tilde{\bb{x}}(T)\|\le\frac{\delta}{2}\|\bb{x}(T)\|.
\end{equation}
In particular, $\tilde{\bb{x}}(T)\ne\bb{0}$, and the exact and approximate solution states satisfy
\begin{equation}\label{eq:taylor-state-error}
\bigl\|\ket{\bb{x}(T)}-\ket{\tilde{\bb{x}}(T)}\bigr\|\le\delta.
\end{equation}
\end{theorem}

\begin{proof}
We follow the argument of Krovi~\cite[Theorem~3]{KroviODE}. For any two nonzero vectors $\bb{x}$ and $\bb{y}$, the triangle inequality gives
\[
\bigl\|\ket{\bb{x}}-\ket{\bb{y}}\bigr\|
\le\frac{2\|\bb{x}-\bb{y}\|}{\|\bb{x}\|}.
\]
Thus it suffices to prove \eqref{eq:taylor-vector-error}, which also ensures that $\tilde{\bb{x}}(T)\ne\bb{0}$ since $\delta/2<1$.

For $t=ih$ with $1\le i\le m$, the preceding decompositions give
\begin{equation}\label{eq:global-error-propagators}
\begin{aligned}
\bb{x}(t)&=\bb{x}^0(t)+\bb{x}^b(t)=T(At)\bb{x}_{\rm in}+S(At)\bb{b},\\
\tilde{\bb{x}}(t)&=\tilde{\bb{x}}^0(t)+\tilde{\bb{x}}^b(t)
=\tilde{T}(At)\bb{x}_{\rm in}+\tilde{S}(At)\bb{b}.
\end{aligned}
\end{equation}
It follows from \eqref{eq:exact-propagators} and \eqref{eq:taylor-polynomials} that
\begin{equation}\label{eq:global-source-identities}
T(At)=S(At)A+I_N,\qquad \tilde{T}(At)=\tilde{S}(At)A+I_N.
\end{equation}
Indeed, using $S_k(Ah)A=T_k(Ah)-I_N$, we obtain
\[
\tilde{S}(At)A=\sum_{j=0}^{i-1}T_k^j(Ah)\bigl(T_k(Ah)-I_N\bigr)
=T_k^i(Ah)-I_N.
\]
In the next display only, we suppress the argument $At$, so $T$ denotes the invertible matrix $T(At)=\e^{At}$. All four propagators commute because they are power series in $A$. Eliminating $\bb{x}_{\rm in}$ from \eqref{eq:global-error-propagators} and using \eqref{eq:global-source-identities}, we obtain
\begin{equation}\label{eq:krovi-global-error-split}
\begin{aligned}
\bb{x}(t)-\tilde{\bb{x}}(t)
&=(T-\tilde{T})\bb{x}_{\rm in}+(S-\tilde{S})\bb{b}\\
&=(T-\tilde{T})T^{-1}\bigl(\bb{x}(t)-S\bb{b}\bigr)+(S-\tilde{S})\bb{b}\\
&=(T-\tilde{T})T^{-1}\bb{x}(t)+(S-\tilde{S})T^{-1}(T-AS)\bb{b}\\
&=\underbrace{(T-\tilde{T})T^{-1}\bb{x}(t)}_{I_1}
+\underbrace{(S-\tilde{S})T^{-1}\bb{b}}_{I_2}.
\end{aligned}
\end{equation}

We express both $I_1$ and $I_2$ in terms of the relative error in a single step. Since $\|Ah\|\le1$, the Taylor remainders satisfy
\[
\|T(Ah)-T_k(Ah)\|\le\frac{\e}{(k+1)!},\qquad
\|S(Ah)-S_k(Ah)\|\le\frac{h\e}{(k+1)!}.
\]
Let $R=T_k(Ah)T(Ah)^{-1}$. Since $\|T(Ah)^{-1}\|=\|\e^{-Ah}\|\le\e$ and \eqref{eq:general-order-condition} implies $m\e^2/(k+1)!\le1$, we obtain
\begin{equation}\label{eq:krovi-relative-step}
\|I_N-R\|\le\frac{\e^2}{(k+1)!},\qquad
\max_{0\le r\le m}\|R^r\|
\le\biggl(1+\frac{\e^2}{(k+1)!}\biggr)^m\le\e.
\end{equation}
For $I_1$, the identity $\tilde T(At)T(At)^{-1}=R^i$ gives
\[
I_1=(I_N-R^i)\bb{x}(t)=(I_N-R)\sum_{j=0}^{i-1}R^j\bb{x}(t).
\]

For $I_2$, let $\bb{d}_j=\bb{x}^b(t_j)-\tilde{\bb{x}}^b(t_j)$, so $\bb{d}_0=\bb{0}$. Subtracting the two recurrences with zero initial data gives
\begin{equation}\label{eq:global-forcing-difference}
\begin{aligned}
\bb{d}_{j+1}
&=T(Ah)\bb{d}_j+\bigl(T(Ah)-T_k(Ah)\bigr)\tilde{\bb{x}}^b(t_j)
+\bigl(S(Ah)-S_k(Ah)\bigr)\bb{b}\\
&=T(Ah)\bb{d}_j+\bigl(S(Ah)-S_k(Ah)\bigr)T_k^j(Ah)\bb{b}.
\end{aligned}
\end{equation}
The second equality follows from $T(Ah)-T_k(Ah)=(S(Ah)-S_k(Ah))A$ and $A\tilde{\bb{x}}^b(t_j)+\bb{b}=T_k^j(Ah)\bb{b}$ by \eqref{eq:global-source-identities}. Iterating \eqref{eq:global-forcing-difference} and multiplying by $T(At)^{-1}$ yields
\begin{equation}
\begin{aligned}
I_2&=T(At)^{-1}\bb{d}_i\\
&=\bigl(S(Ah)-S_k(Ah)\bigr)T(At)^{-1}
\sum_{j=0}^{i-1}T^{i-1-j}(Ah)T_k^j(Ah)\bb{b}\\
&=\bigl(S(Ah)-S_k(Ah)\bigr)T(Ah)^{-1}\sum_{j=0}^{i-1}R^j\bb{b}.
\end{aligned}
\end{equation}
Consequently, by \eqref{eq:krovi-relative-step},
\[
\|I_1\|\le\frac{i\e^3}{(k+1)!}\|\bb{x}(t)\|,\qquad
\|I_2\|\le\frac{t\e^3}{(k+1)!}\|\bb{b}\|.
\]
Substituting these estimates into \eqref{eq:krovi-global-error-split} gives
\begin{equation}\label{eq:krovi-all-node-error}
\|\bb{x}_{i,h}-\bb{x}_{i,0}\|
\le\frac{i\e^3}{(k+1)!}\bigl(\|\bb{x}_{i,h}\|+h\|\bb{b}\|\bigr),
\qquad 0\le i\le m,
\end{equation}
where equality holds at $i=0$ because the initial values coincide. Taking $i=m$ and using \eqref{eq:general-order-condition}, we obtain
\[
\frac{\|\bb{x}(T)-\tilde{\bb{x}}(T)\|}{\|\bb{x}(T)\|}
\le\frac{m\e^3}{(k+1)!}
\biggl(1+\frac{h\|\bb{b}\|}{\|\bb{x}(T)\|}\biggr)
\le\frac{\delta}{2}.
\]
This proves \eqref{eq:taylor-vector-error} and hence \eqref{eq:taylor-state-error}.
\end{proof}

The factorization used to bound $I_1$ also controls the growth of the numerical propagator.

\begin{lemma}\label{lem:taylor-powers}
Under the assumptions of Theorem~\ref{thm:solution-error}, we have
\[
\|T_k^\ell(Ah)\|\le C(A)(1+\delta),\qquad 0\le\ell\le m,
\]
where $C(A)$ satisfies \eqref{eq:exponential-growth}.
\end{lemma}
\begin{proof}
For $R=T_k(Ah)T(Ah)^{-1}$, \eqref{eq:krovi-relative-step} and \eqref{eq:general-order-condition} give
\[
\|I_N-R^\ell\|\le\|I_N-R\|\sum_{j=0}^{\ell-1}\|R^j\|
\le\frac{\ell\e^3}{(k+1)!}\le\frac{\delta}{2}.
\]
Since $T_k^\ell(Ah)=\e^{A\ell h}R^\ell$, we obtain
$\|T_k^\ell(Ah)\|\le C(A)(1+\delta/2)\le C(A)(1+\delta)$.
\end{proof}

\subsection{Condition number}\label{sec:inverse-norm-estimates}

We keep $L\ge1$ arbitrary and first analyze $C_{m,k,L}(Ah)$ before scaling the initial equation. We then show that the scaling in \eqref{eq:initial-row-scaling} preserves the order of the condition-number bound.

\begin{lemma}\label{lem:coefficient-norm}
If $\|Ah\|\le1$, the matrix $C_{m,k,L}(Ah)$ in \eqref{eq:coefficient-matrix} satisfies
\begin{equation}
\|C_{m,k,L}(Ah)\|\le5+\frac{2}{\sqrt3}.
\end{equation}
\end{lemma}
\begin{proof}
Let $C_2,C_3,C_4$ denote the three terms subtracted from $I_{(d+1)N}$ in \eqref{eq:coefficient-matrix}, in that order. The weighted shifts $C_2$ and $C_4$ have norms $2\|Ah\|$ and $2$, respectively. The nonzero block rows of $C_3$ have disjoint supports and the same weights $2^{-j}$, so $\|C_3\|=s_k:=(\sum_{j=0}^k4^{-j})^{1/2}$. The triangle inequality gives
\[
\|C_{m,k,L}(Ah)\|\le3+2\|Ah\|+s_k\le5+\frac{2}{\sqrt3}.
\]
For the block-encoding in Section~\ref{sec:quantum-implementation}, we use $\|A\|\le\alpha_A$ to obtain
\begin{equation}\label{eq:coefficient-normalization}
\|C_{m,k,L}(Ah)\|\le\alpha_C,\qquad \alpha_C:=3+2\alpha_Ah+s_k.
\end{equation}
In particular, $\alpha_C\le5+2/\sqrt3$ whenever $\alpha_Ah\le1$.
\end{proof}

For the inverse-norm estimate, let $M$ denote the bound in Lemma~\ref{lem:taylor-powers} and let $c_0$ bound the contribution of the auxiliary vectors within one step. Specifically, set
\begin{equation}\label{Mc0}
M=C(A)(1+\delta),\qquad c_0=\biggl(\sum_{j=0}^{\infty}\frac{4^j}{(j!)^2}\biggr)^{1/2}.
\end{equation}
For a right-hand side supported on the $b$th Taylor coefficient of a time step, the update to the next step involves the polynomial
\[
T_{b,k}(z)=\sum_{j=b}^k\frac{b!\,z^{j-b}}{j!},\qquad 0\le b\le k.
\]
Since $(b+r)!\ge b!\,r!$, the condition $\|Ah\|\le1$ implies
\begin{equation}\label{eq:partial-taylor-polynomial}
\|T_{b,k}(Ah)\|\le\sum_{r=0}^{k-b}\frac{b!}{(b+r)!}
\le\sum_{r=0}^{k-b}\frac{1}{r!}\le\e.
\end{equation}

\begin{theorem}\label{thm:inverse-norm-bounds}
Under the assumptions of Theorem~\ref{thm:solution-error}, for any integer $L\ge1$ we have
\begin{equation}
\begin{aligned}
\|C_{m,k,L}(Ah)^{-1}\|&=\mathcal O\!\bigl(C(A)(m+2^L\sqrt m)\bigr),\\
\kappa\bigl(C_{m,k,L}(Ah)\bigr)&=\mathcal O\!\bigl(C(A)(m+2^L\sqrt m)\bigr).
\end{aligned}
\end{equation}
The implicit constants are independent of the truncation order $k$.
\end{theorem}
\begin{proof}
Following the algorithms in \cite{BerryChilds2017ODE,KroviODE}, we bound the solution for an arbitrary right-hand side by using
\[
\|C_{m,k,L}(Ah)^{-1}\|
=\sup_{\|\bb{B}\|\le1}\|C_{m,k,L}(Ah)^{-1}\bb{B}\|.
\]
We partition $\bb{B}$ in the same way as the solution vector $\bb{X}$ in \eqref{eq:encoded-system} and write
\[
\begin{aligned}
\bb{B}
&=[\bb{\beta}_{0,0};\ldots;\bb{\beta}_{0,k};\ldots;
\bb{\beta}_{m-1,0};\ldots;\bb{\beta}_{m-1,k};
\bb{\beta}_{m,0};\ldots;\bb{\beta}_{m,L}]\\
&=\sum_{a=0}^{m-1}\sum_{b=0}^k\bb{B}_{a,b}+\sum_{b=0}^L\bb{B}_{m,b},
\qquad \bb{B}_{a,b}=\ket{a(k+1)+b}\otimes\bb{\beta}_{a,b}.
\end{aligned}
\]
Since the vectors $\bb{B}_{a,b}$ have disjoint supports,
\[
\|\bb{B}\|^2=\sum_{a=0}^{m-1}\sum_{b=0}^k\|\bb{\beta}_{a,b}\|^2
+\sum_{b=0}^L\|\bb{\beta}_{m,b}\|^2.
\]
For each $\bb{B}_{a,b}$, let
\begin{equation}
\bb{y}_{a,b}=C_{m,k,L}(Ah)^{-1}\bb{B}_{a,b},
\end{equation}
and denote the $(i,j)$ block of $\bb{y}_{a,b}$ by $\bb{x}_{i,j}^{a,b}$. We distinguish a contribution at a time step from one in the terminal blocks.

\medskip
\noindent\textbf{Case 1.} $0\le a<m$ and $0\le b\le k$.
Since $\bb{B}_{a,b}$ is supported on block $(a,b)$ and the matrix is block lower triangular, all preceding solution blocks vanish. Thus
\[
\bb{x}_{i,j}^{a,b}=\bb{0}\quad(0\le i<a,\ 0\le j\le k),\qquad
\bb{x}_{a,j}^{a,b}=\bb{0}\quad(0\le j<b).
\]
For $0<b<k$, the equations at step $a$ take the form
\[
\begin{bmatrix}
I_N&&&&&\\
\ddots&\ddots&&&&\\
&-2Ah/b&I_N&&&\\
&&\ddots&\ddots&&\\
&&&-2Ah/k&I_N&\\
-I_N&\cdots&-2^{-b}I_N&\cdots&-2^{-k}I_N&I_N
\end{bmatrix}
\begin{bmatrix}
\bb{x}_{a,0}^{a,b}\\ \vdots\\ \bb{x}_{a,b}^{a,b}\\ \vdots\\ \bb{x}_{a,k}^{a,b}\\ \bb{x}_{a+1,0}^{a,b}
\end{bmatrix}
=
\begin{bmatrix}
\bb{0}\\ \vdots\\ \bb{\beta}_{a,b}\\ \vdots\\ \bb{0}\\ \bb{0}
\end{bmatrix}.
\]
For $b=0$ and $b=k$, the nonzero entry moves to the first and last Taylor rows, respectively. In every case $\bb{x}_{a,b}^{a,b}=\bb{\beta}_{a,b}$. Successive substitution gives
\begin{equation}\label{eq:local-inverse}
\bb{x}_{a,j}^{a,b}=\frac{b!(2Ah)^{j-b}}{j!}\bb{\beta}_{a,b},
\qquad b\le j\le k.
\end{equation}
It follows from \eqref{eq:rescaled-connection} that
\begin{equation}\label{eq:connection-inverse}
\bb{x}_{a+1,0}^{a,b}
=\sum_{j=b}^k2^{-j}\frac{b!(2Ah)^{j-b}}{j!}\bb{\beta}_{a,b}
=2^{-b}T_{b,k}(Ah)\bb{\beta}_{a,b}.
\end{equation}

All subsequent equations have zero right-hand sides. Thus, for $a+1\le i<m$ and $0\le j\le k$,
\[
\bb{x}_{i,j}^{a,b}=\frac{(2Ah)^j}{j!}\bb{x}_{i,0}^{a,b},\qquad
\bb{x}_{i+1,0}^{a,b}=T_k(Ah)\bb{x}_{i,0}^{a,b}.
\]
Repeating this procedure and using \eqref{eq:gain-chain} for the appended blocks, we obtain
\begin{equation}\label{eq:history-inverse}
\begin{alignedat}{2}
\bb{x}_{i,0}^{a,b}
&=2^{-b}T_k^{i-a-1}(Ah)T_{b,k}(Ah)\bb{\beta}_{a,b},
&\qquad &a+1\le i\le m,\\
\bb{x}_{m,\ell}^{a,b}
&=2^\ell\bb{x}_{m,0}^{a,b}
=2^{\ell-b}T_k^{m-a-1}(Ah)T_{b,k}(Ah)\bb{\beta}_{a,b},
&&0\le\ell\le L.
\end{alignedat}
\end{equation}

We next estimate the norms of these vectors. Since $\|Ah\|\le1$, \eqref{eq:local-inverse} gives
\begin{equation}\label{eq:local-inverse-bound}
\|\bb{x}_{a,j}^{a,b}\|\le\frac{2^{j-b}b!}{j!}\|\bb{\beta}_{a,b}\|
\le\frac{2^{j-b}}{(j-b)!}\|\bb{\beta}_{a,b}\|,\qquad b\le j\le k.
\end{equation}
For subsequent time steps, Lemma~\ref{lem:taylor-powers} gives $\|T_k^r(Ah)\|\le M$ for $0\le r\le m$. Applying this estimate and \eqref{eq:partial-taylor-polynomial} to \eqref{eq:history-inverse}, we obtain
\[
\|\bb{x}_{i,0}^{a,b}\|
\le 2^{-b}\|T_k^{i-a-1}(Ah)\|\,\|T_{b,k}(Ah)\|\,\|\bb{\beta}_{a,b}\|
\le 2^{-b}\e M\|\bb{\beta}_{a,b}\|,\qquad a+1\le i\le m.
\]
Moreover, for any $\bb{z}\in\mathbb C^N$,
\begin{equation}\label{eq:local-maps}
\sum_{j=0}^k\left\|\frac{(2Ah)^j}{j!}\bb{z}\right\|^2
\le\sum_{j=0}^k\frac{4^j}{(j!)^2}\|\bb{z}\|^2
\le c_0^2\|\bb{z}\|^2.
\end{equation}

The factor $2^{-b}$ in \eqref{eq:connection-inverse} first appears at step $a+1$. To retain it when summing over $b$, we split $\bb{y}_{a,b}=\bb{u}_{a,b}+\bb{v}_{a,b}$. Here $\bb{u}_{a,b}$ agrees with $\bb{y}_{a,b}$ at step $a$ and vanishes elsewhere, while $\bb{v}_{a,b}$ contains all later blocks. Applying \eqref{eq:local-maps} to the remaining time steps and \eqref{eq:history-inverse} to the terminal blocks gives
\begin{equation}\label{eq:propagated-contribution}
\begin{aligned}
\|\bb{v}_{a,b}\|^2
&=\sum_{i=a+1}^{m-1}\sum_{j=0}^k\|\bb{x}_{i,j}^{a,b}\|^2
+\sum_{\ell=0}^L\|\bb{x}_{m,\ell}^{a,b}\|^2\\
&\le c_0^2\sum_{i=a+1}^{m-1}\|\bb{x}_{i,0}^{a,b}\|^2
+\frac{4^{L+1}-1}{3}\|\bb{x}_{m,0}^{a,b}\|^2\\
&\le4^{-b}\e^2M^2\biggl((m-a-1)c_0^2+\frac{4^{L+1}-1}{3}\biggr)
\|\bb{\beta}_{a,b}\|^2.
\end{aligned}
\end{equation}

\medskip
\noindent\textbf{Case 2.} $a=m$ and $0\le b\le L$.
In this case, $\bb{\beta}_{m,b}$ lies in the terminal block. Hence $\bb{x}_{i,j}^{m,b}=\bb{0}$ for $0\le i<m$ and $0\le j\le k$. For $0<b<L$, the remaining equations are
\[
\begin{bmatrix}
I_N&&&&\\
\ddots&\ddots&&&\\
&-2I_N&I_N&&\\
&&\ddots&\ddots&\\
&&&-2I_N&I_N
\end{bmatrix}
\begin{bmatrix}
\bb{x}_{m,0}^{m,b}\\ \vdots\\ \bb{x}_{m,b}^{m,b}\\ \vdots\\ \bb{x}_{m,L}^{m,b}
\end{bmatrix}
=
\begin{bmatrix}
\bb{0}\\ \vdots\\ \bb{\beta}_{m,b}\\ \vdots\\ \bb{0}
\end{bmatrix}.
\]
Solving these equations, including the cases $b=0$ and $b=L$, gives
\[
\bb{x}_{m,\ell}^{m,b}=
\begin{cases}
\bb{0},&0\le\ell<b,\\
2^{\ell-b}\bb{\beta}_{m,b},&b\le\ell\le L.
\end{cases}
\]
Consequently,
\begin{equation}\label{eq:terminal-contribution}
\|\bb{y}_{m,b}\|^2
=\sum_{\ell=b}^L4^{\ell-b}\|\bb{\beta}_{m,b}\|^2
=\frac{4^{L-b+1}-1}{3}\|\bb{\beta}_{m,b}\|^2.
\end{equation}

Combining the two cases by linearity gives
\[
C_{m,k,L}(Ah)^{-1}\bb{B}
=\sum_{a=0}^{m-1}\sum_{b=0}^k\bb{u}_{a,b}
+\sum_{a=0}^{m-1}\sum_{b=0}^k\bb{v}_{a,b}
+\sum_{b=0}^L\bb{y}_{m,b}.
\]
For the first sum, we group the terms in \eqref{eq:local-inverse} according to $r=j-b$. For fixed $r$, distinct pairs $(a,b)$ contribute to distinct blocks $(a,b+r)$. Thus the triangle inequality over $r$ and \eqref{eq:local-inverse-bound} give
\begin{equation}\label{eq:local-sum}
\begin{aligned}
\biggl\|\sum_{a=0}^{m-1}\sum_{b=0}^k\bb{u}_{a,b}\biggr\|
&\le\sum_{r=0}^k\biggl(\sum_{a=0}^{m-1}\sum_{b=0}^{k-r}
\|\bb{x}_{a,b+r}^{a,b}\|^2\biggr)^{1/2}\\
&\le\sum_{r=0}^k\frac{2^r}{r!}\|\bb{B}\|\le\e^2\|\bb{B}\|.
\end{aligned}
\end{equation}
For the second sum, we apply the triangle inequality and then the Cauchy--Schwarz inequality, retaining the factor $2^{-b}$ from \eqref{eq:propagated-contribution}. This gives
\begin{equation}
\begin{aligned}
\biggl\|\sum_{a=0}^{m-1}\sum_{b=0}^k\bb{v}_{a,b}\biggr\|^2
&\le\e^2M^2\sum_{a=0}^{m-1}\sum_{b=0}^k4^{-b}
\biggl((m-a-1)c_0^2+\frac{4^{L+1}-1}{3}\biggr)\|\bb{B}\|^2\\
&\le\frac{4\e^2M^2}{3}\biggl(\frac{m(m-1)}{2}c_0^2
+m\frac{4^{L+1}-1}{3}\biggr)\|\bb{B}\|^2,
\end{aligned}
\end{equation}
where we used $\sum_{b=0}^k4^{-b}\le4/3$ and $\sum_{a=0}^{m-1}(m-a-1)=m(m-1)/2$. Similarly, \eqref{eq:terminal-contribution} gives
\begin{equation}\label{eq:terminal-sum}
\biggl\|\sum_{b=0}^L\bb{y}_{m,b}\biggr\|
\le\frac{2^{L+1}}{\sqrt3}\biggl(\sum_{b=0}^L4^{-b}\biggr)^{1/2}\|\bb{B}\|
\le2^{L+1}\|\bb{B}\|.
\end{equation}

Combining \eqref{eq:local-sum}--\eqref{eq:terminal-sum} and using $\sqrt{m(m-1)/2}\le m-1$ for $m\ge1$, we conclude that
\begin{equation}\label{eq:gain-inverse-bound}
\|C_{m,k,L}(Ah)^{-1}\|
\le\e^2+\frac{2\e c_0 M}{\sqrt3}(m-1)
+\frac{2^{L+2}\e M}{3}\sqrt m+2^{L+1}.
\end{equation}
Since $1\le C(A)\le M<2C(A)$ and $m\ge1$, the right-hand side is $\mathcal O\!\bigl(C(A)(m+2^L\sqrt m)\bigr)$. Lemma~\ref{lem:coefficient-norm} gives the same bound for the condition number.
\end{proof}

Scaling the initial equation by $m^{-1/2}$ multiplies only the first block column of the inverse by $\sqrt m$. Estimating this column separately avoids introducing an extra factor of $\sqrt m$ in the condition-number bound.

\begin{lemma}\label{lem:initial-scaled-inverse}
Under the assumptions of Theorem~\ref{thm:inverse-norm-bounds}, the matrix $C$ in \eqref{eq:initial-row-scaling} satisfies
\begin{equation}\label{eq:scaled-condition-number}
\|C^{-1}\|\le M\bigl(36m+8\cdot2^L\sqrt m\bigr),\qquad
\kappa(C)=\mathcal O\!\bigl(C(A)(m+2^L\sqrt m)\bigr).
\end{equation}
\end{lemma}
\begin{proof}
By \eqref{eq:coefficient-normalization}, scaling the first block row by $m^{-1/2}\le1$ gives $\|C\|\le\|C_{m,k,L}(Ah)\|\le\alpha_C$. To bound the first block column of the inverse before scaling, let $\bb z\in\mathbb C^N$ and solve $C_{m,k,L}(Ah)\bb Y=\ket0\otimes\bb z$. The solution blocks are
\[
\begin{alignedat}{2} \bb y_{i,j}&=\frac{(2Ah)^j}{j!}T_k^i(Ah)\bb z, &\qquad&0\le i<m,\quad0\le j\le k,\\ \bb y_{m,\ell}&=2^\ell T_k^m(Ah)\bb z, &&0\le\ell\le L. \end{alignedat}
\]
By Lemma~\ref{lem:taylor-powers}, $\|T_k^r(Ah)\|\le M$ for $0\le r\le m$. Combining this bound with \eqref{eq:local-maps} gives
\begin{equation}\label{eq:initial-column-bound}
\|C_{m,k,L}(Ah)^{-1}(\ket0\otimes\bb z)\|^2\le M^2\biggl(mc_0^2+\frac{4^{L+1}-1}{3}\biggr)\|\bb z\|^2.
\end{equation}
Undoing the row scaling in \eqref{eq:initial-row-scaling} gives
\begin{equation}\label{eq:scaled-inverse-identity}
C^{-1}=C_{m,k,L}(Ah)^{-1}\bigl(I_{(d+1)N}+(\sqrt m-1)(\ket0\bra0\otimes I_N)\bigr).
\end{equation}
Taking norms in \eqref{eq:scaled-inverse-identity} and using \eqref{eq:initial-column-bound} gives
\begin{equation}
\|C^{-1}\|\le\|C_{m,k,L}(Ah)^{-1}\|+M(\sqrt m-1)\biggl(mc_0^2+\frac{4^{L+1}-1}{3}\biggr)^{1/2}.
\end{equation}
Using $M\ge1$, $\e<3$, and $c_0\le\sum_{j\ge0}2^j/j!=\e^2<8$ in \eqref{eq:gain-inverse-bound}, we bound the first term by $M(28m+6\cdot2^L\sqrt m)$. The second term is at most
\[
M\sqrt m\left(c_0\sqrt m+\frac{2^{L+1}}{\sqrt3}\right)
\le M\bigl(8m+2\cdot2^L\sqrt m\bigr).
\]
Adding the two bounds and using $\|C\|\le5+2/\sqrt3$ from Lemma~\ref{lem:coefficient-norm} proves \eqref{eq:scaled-condition-number}.
\end{proof}

\section{Quantum algorithm and query complexity}\label{sec:implementation}

This section presents the encoding of the linear system and analyze the query complexity.

\subsection{The quantum algorithm}\label{sec:quantum-implementation}

The last block of the solution $\bb X$ to \eqref{eq:encoded-system} is $\bb x_{m,L}=2^L\bb x_{m,0}$. For the exact solution state, measuring the index register and obtaining $d$ leaves the value register in the normalized Taylor state $\ket{\bb x_{m,0}}$ at time $T$. The Taylor order $k$ controls the approximation error, and the number $L$ of terminal copies controls the recovery probability.

\paragraph*{Step 1. Choose the discretization and terminal weights.}
Set the Taylor error tolerance to $\delta=\epsilon/8$ and choose
\begin{equation}\label{eq:step-choice}
m=\lceil\alpha_AT\rceil,\qquad h=T/m,
\end{equation}
so that $\|Ah\|\le\alpha_Ah\le1$. We require the Taylor order $k$ to satisfy
\begin{equation}\label{eq:order-choice}
(k+1)!\ge\frac{64m\e^3C(A)g}{\epsilon}.
\end{equation}
Since $C(A)g\ge1$ and $C(A)\ge1$, \eqref{eq:source-ratio} gives
\[
1+\frac{h\|\bb b\|}{\|\bb x(T)\|}\le1+\frac{g}{m}\le2C(A)g.
\]
Hence \eqref{eq:order-choice} implies \eqref{eq:general-order-condition}, and Theorem~\ref{thm:solution-error} bounds the error in the normalized Taylor approximation by $\epsilon/8$.

For the circuit in Appendix~\ref{app:block-encoding}, we choose $k+1$ to be a power of two. Let $k_0$ be the smallest positive integer satisfying \eqref{eq:order-choice} and set
\begin{equation}\label{eq:binary-order-choice}
k=2^{\lceil\log_2(k_0+1)\rceil}-1.
\end{equation}
Then $k_0\le k\le2k_0$, so \eqref{eq:order-choice} still holds. Since $k+1=2^r$ for some integer $r$, the lowest $r$ bits of $i(k+1)+j$ encode $j$. The circuit can therefore update $j$ independently of $i$.

For the terminal copies in \eqref{eq:gain-chain}, let $c_0$ be as in \eqref{Mc0} and choose the unique integer $L$ satisfying
\begin{equation}\label{eq:gain-length}
4C(A)g\sqrt{m(25c_0^2-21)}\le2^L<8C(A)g\sqrt{m(25c_0^2-21)}.
\end{equation}
The lower bound ensures that the last block can be recovered with constant probability, as shown in Lemma~\ref{lem:terminal-recovery}. Since $c_0^2\ge5$ and $C(A)g\ge1$, it also gives $2^L>40\sqrt m$. Taking $M=C(A)(1+\epsilon/8)<2C(A)$ in Lemma~\ref{lem:initial-scaled-inverse} yields
\begin{equation}\label{eq:initial-scaled-inverse}
\|C^{-1}\|\le M\bigl(36m+8\cdot2^L\sqrt m\bigr)<32C(A)\,2^L\sqrt m.
\end{equation}
The upper bound in \eqref{eq:gain-length} then gives $\kappa(C)=\mathcal O(C(A)^2gm)$.

\paragraph*{Step 2. Form a normalized Hermitian system.}
Assumption~\ref{ass:qlsa} requires a Hermitian matrix of norm at most one. To encode the $d+1$ blocks of $\bb X$, where $d=m(k+1)+L$, we use $q=\lceil\log_2(d+1)\rceil$ index qubits. The unused labels correspond to $N_{\rm pad}=(2^q-d-1)N$ coordinates.

With $\alpha_C$ from \eqref{eq:coefficient-normalization}, define
\begin{equation}\label{eq:normalized-system-parameters}
\bar C=\frac{C\oplus I_{N_{\rm pad}}}{\alpha_C},\qquad
\bb f=\frac{\bb F\oplus\bb0_{N_{\rm pad}}}{\|\bb F\|}.
\end{equation}
The identity block preserves invertibility, and the zero padding of $\bb F$ makes the solution vanish on the unused coordinates. We omit both padding blocks if $N_{\rm pad}=0$. It follows that
\begin{equation}\label{eq:scaled-solution-norm}
\bar C^{-1}\bb f=\frac{\alpha_C}{\|\bb F\|}(\bb X\oplus\bb0_{N_{\rm pad}}),\qquad
s:=\|\bar C^{-1}\bb f\|=\frac{\alpha_C\|\bb X\|}{\|\bb F\|}.
\end{equation}

One additional qubit suffices for the Hermitian dilation
\begin{equation}\label{eq:hermitian-extension}
B=\begin{bmatrix}O&\bar C\\ \bar C^\dagger&O\end{bmatrix},\qquad
B^{-1}\bigl(\ket0\otimes\ket{\bb f}\bigr)=s\,\ket1\otimes\ket{\bb X_{\rm pad}},
\end{equation}
where $\bb X_{\rm pad}:=\bb X\oplus\bb0_{N_{\rm pad}}$ and $\|\bb X_{\rm pad}\|=\|\bb X\|$. Since $B^2=\diag(\bar C\bar C^\dagger,\bar C^\dagger\bar C)$, we have $\|B\|=\|\bar C\|\le1$ and $\|B^{-1}\|=\|\bar C^{-1}\|$.

\paragraph*{Step 3. Construct the matrix oracle.}
To block-encode $B$ with normalization $1$, we use the following block-encoding of the padded coefficient matrix.

\begin{lemma}\label{lem:block-encode-C}
Let $k$ be given by \eqref{eq:binary-order-choice} and $\alpha_C$ by
\eqref{eq:coefficient-normalization}. There is an
$(\alpha_C,m_A+5,0)$-block-encoding $U_C$ of $C\oplus I_{N_{\rm pad}}$. Each call to $U_C$ uses at most one controlled
query to $U_A$ and $\mathcal O(k+q)$ additional single-qubit and two-qubit
gates. The circuit uses $\mathcal O(q)$ clean work qubits, each initialized to $\ket0$ and restored to $\ket0$ after use.
\end{lemma}
\begin{proof}
The proof is given in Appendix~\ref{app:block-encoding}.
\end{proof}

By \eqref{eq:normalized-system-parameters}, $U_C$ also encodes $\bar C$ exactly with normalization $1$. A Pauli $X$ gate on the dilation qubit and one controlled call each to $U_C$ and $U_C^\dagger$ give the block-encoding $U_B$ of $B$ described in Appendix~\ref{app:block-encoding}. Each call to $U_B$ thus uses at most two queries to $U_A$ and $\mathcal O(k+q)$ additional single-qubit and two-qubit gates.

\paragraph*{Step 4. Prepare the right-hand side.}
The second oracle prepares $\ket0\otimes\ket{\bb f}$ in \eqref{eq:hermitian-extension}. Leaving the dilation qubit in $\ket0$, we group the $m$ forcing terms in \eqref{eq:source-vector} into a uniform superposition to obtain
\begin{equation}\label{eq:scaled-source-state}
\ket{\bb f}=\frac{1}{\sqrt m\,\|\bb F\|}\biggl[\|\bb x_{\rm in}\|\ket0\ket{\bb{x}_{\rm in}}+2T\|\bb b\|\biggl(\frac1{\sqrt m}\sum_{i=0}^{m-1}\ket{i(k+1)+1}\biggr)\ket{\bb b}\biggr].
\end{equation}
The factor $1/\sqrt m$ inside the parentheses normalizes the superposition of time indices. Each forcing block thus has coefficient $2T/m=2h$ before division by $\|\bb F\|$.

Following Refs.~\cite{BerryChilds2017ODE,KroviODE}, we rotate the least significant index qubit to give the $\ket0$ and $\ket1$ branches amplitudes proportional to $\|\bb x_{\rm in}\|$ and $2T\|\bb b\|$, respectively. Controlled calls to $O_x$ and $O_b$ prepare the corresponding states in the value register. If either input vector vanishes, we omit its term in \eqref{eq:scaled-source-state} and the corresponding oracle call.

On the $\ket1$ branch, the lowest $r$ index qubits already encode $1$. Since $k+1=2^r$, preparing the upper $q-r$ qubits in $m^{-1/2}\sum_{i=0}^{m-1}\ket i$ gives precisely the labels $i(k+1)+1$.

For arbitrary $m$, we generate the bits from most to least significant, recording whether the prefix agrees with that of $m-1$. For a smaller prefix, we apply a Hadamard gate. For an equal prefix, we rotate the next qubit so that the probabilities of $0$ and $1$ are proportional to the numbers of valid completions. Each bit requires a constant number of gates. We uncompute the flags in reverse order.

In total, preparing $\ket0\otimes\ket{\bb f}$ uses at most one query to each of $O_x$ and $O_b$ and $\mathcal O(q)$ additional single-qubit and two-qubit gates.

\paragraph*{Step 5. Compute the classical inputs to the QLSA.}
Assumption~\ref{ass:qlsa} requires an upper bound $\kappa$ on $\|B^{-1}\|$ and an estimate $\widehat s$ of the solution norm $s$. The quantities $\kappa$ and $\kappa/s$ determine the matrix and state-preparation query bounds, respectively.

Since $\|B^{-1}\|=\|\bar C^{-1}\|$, we use \eqref{eq:initial-scaled-inverse} and \eqref{eq:normalized-system-parameters} to set
\begin{equation}\label{eq:solver-inverse-norm-bound}
\kappa=32\cdot 2^{L+\lceil\log_2(\alpha_C C(A)\sqrt m)\rceil}.
\end{equation}
To estimate $s$, we use the fact that $\|\bb X\|$ is comparable to the norm of its last block. The latter can be estimated from $2^L$, $g$, and the source norms.

\begin{lemma}\label{lem:solution-norm-estimate}
Let $m,h,k,L$ satisfy \eqref{eq:step-choice}, \eqref{eq:order-choice}, and \eqref{eq:gain-length}, and let $s$ and $\kappa$ be given by \eqref{eq:scaled-solution-norm} and \eqref{eq:solver-inverse-norm-bound}, respectively. Then $\kappa=\mathcal O(C(A)^2gm)$ and $\kappa/s<133C(A)g$. From $m$, $L$, $\alpha_C$, $g$, $T$, and the given source norms, one can compute an estimate $\widehat s$ satisfying
\begin{equation}\label{eq:solution-norm-estimate}
\frac{s}{2}\le\widehat{s}\le2s.
\end{equation}
\end{lemma}
\begin{proof}
Since $\|C\|\le\alpha_C$ by Lemma~\ref{lem:initial-scaled-inverse} and $\alpha_C\ge1$, \eqref{eq:normalized-system-parameters} gives $\|\bar C\|\le1$. Equations~\eqref{eq:initial-scaled-inverse} and~\eqref{eq:solver-inverse-norm-bound} give $\kappa\ge2$ and
\[
\|\bar C^{-1}\|<32\alpha_C C(A)\,2^L\sqrt m\le\kappa<64\alpha_C C(A)\,2^L\sqrt m.
\]
By \eqref{eq:gain-length} and \eqref{eq:coefficient-normalization}, $\kappa=\mathcal O(C(A)^2gm)$. Since $\|\bb f\|=1$, we also have $1\le s\le\kappa$.

To bound $\kappa/s$, we use $\|\bb x_{m,L}\|\le\|\bb X\|\le\sqrt{19/12}\,\|\bb x_{m,L}\|$ from \eqref{eq:total-success} in Section~\ref{sec:terminal-recovery}. This estimate for the exact solution $\bb X$ uses only the Taylor approximation and the terminal weights. Combining it with \eqref{eq:gain-chain} and \eqref{eq:taylor-vector-error} for $\delta=\epsilon/8\le1/16$ yields
\begin{equation}\label{eq:solution-norm-comparison}
\frac{31}{32}\,2^L\|\bb x(T)\|\le\|\bb X\|\le\frac{33}{32}\sqrt{\frac{19}{12}}\,2^L\|\bb x(T)\|.
\end{equation}
By \eqref{eq:scaled-solution-norm}, $\kappa/s=\kappa\|\bb F\|/(\alpha_C\|\bb X\|)$. The factor $2^L$ cancels between the bounds on $\kappa$ and $\|\bb X\|$, and the factor $m^{-1/2}$ in $\|\bb F\|$ cancels the remaining $\sqrt m$. Using \eqref{eq:solution-norm-comparison}, $\sqrt m\,\|\bb F\|\le 2(\|\bb x_{\rm in}\|+T\|\bb b\|)$ from \eqref{eq:scaled-source-norm}, and $\rho\le g$ from \eqref{eq:source-ratio}, we obtain
\begin{equation}\label{eq:source-query-bound}
\frac{\kappa}{s}<\frac{4096}{31}\,C(A)\rho<133C(A)g.
\end{equation}

Finally, we compute $\|\bb F\|$ from \eqref{eq:scaled-source-norm} and set
\begin{equation}\label{eq:computed-solution-norm-estimate}
\widehat s=\frac{4\alpha_C2^L\bigl(\|\bb x_{\rm in}\|+T\|\bb b\|\bigr)}{3g\|\bb F\|}.
\end{equation}
The estimate $g$ in \eqref{eq:source-ratio} gives
\begin{equation}\label{eq:terminal-norm-scale}
\frac{\|\bb x(T)\|}{2}\le\frac{\|\bb x_{\rm in}\|+T\|\bb b\|}{g}\le\|\bb x(T)\|.
\end{equation}
Dividing \eqref{eq:computed-solution-norm-estimate} by \eqref{eq:scaled-solution-norm} and applying \eqref{eq:terminal-norm-scale} and \eqref{eq:solution-norm-comparison} gives
\[
\frac12<\frac{64}{99}\sqrt{\frac{12}{19}}\le\frac{\widehat s}{s}\le\frac{128}{93}<2,
\]
which proves \eqref{eq:solution-norm-estimate}.
\end{proof}

\paragraph*{Step 6. Solve the system and recover the final state.}
In each trial, we run the QLSA with the oracles from Steps~3 and~4, the parameters $\kappa$ and $\widehat s$ from \eqref{eq:solver-inverse-norm-bound} and \eqref{eq:computed-solution-norm-estimate}, and tolerance $\eta=\epsilon/128$. When the QLSA flags success, its output is within distance $\eta$ of $\ket1\otimes\ket{\bb X_{\rm pad}}$.

We then measure the dilation qubit and the index register in the computational basis. If the outcome is $(1,d)$, we return the state of the value register and flag success. If either the QLSA or the measurement fails, we repeat the trial with fresh registers. We flag failure if no trial succeeds within a fixed constant number of attempts. Section~\ref{sec:terminal-recovery} analyzes the recovery probability and the error in the returned state.

\subsection{Solution recovery}\label{sec:terminal-recovery}
Since $\bb{x}_{m,0}\ne\bb0$ by Theorem~\ref{thm:solution-error}, \eqref{eq:gain-chain} gives
\[
(\bra d\otimes I_N)\ket{\bb X_{\rm pad}}
=\frac{\bb{x}_{m,L}}{\|\bb X\|}
=\frac{2^L\|\bb{x}_{m,0}\|}{\|\bb X\|}\ket{\bb{x}_{m,0}}.
\]
Thus measuring the last block of the exact state recovers $\ket{\bb{x}_{m,0}}$ after normalization. We next bound the probability of this outcome and the error in the recovered state when the QLSA output is approximate.

\begin{lemma}\label{lem:terminal-recovery}
Let $m,h,k,L$ be given by \eqref{eq:step-choice}, \eqref{eq:order-choice}, and \eqref{eq:gain-length}, and let $\bb{X}$ solve \eqref{eq:encoded-system}. Suppose the normalized state $\ket{\Psi}$ satisfies $\|\ket{\Psi}-\ket1\otimes\ket{\bb X_{\rm pad}}\|\le\eta\le\epsilon/64$. For $\ket{\Psi}$, the recovery measurement succeeds with probability at least $9/16$. Upon successful recovery, the output state satisfies
\[
\bigl\|\ket{\bb{x}_T}-\ket{\bb{x}(T)}\bigr\|<\epsilon.
\]
\end{lemma}

\begin{proof}
By \eqref{eq:taylor-vector-error} with $\delta=\epsilon/8$, we have
$\|\bb{x}_{m,0}\|\ge(1-\epsilon/16)\|\bb{x}(T)\|\ge\|\bb{x}(T)\|/2>0$.

To bound the contribution of the preceding time steps, we use $\|\e^{At}\|\le C(A)$ on $[0,T]$. By \eqref{eq:exact-solution} and \eqref{eq:source-ratio},
\begin{equation}\label{eq:intro-growth-comparison}
\|\bb{x}(t)\|\le C(A)\bigl(\|\bb{x}_{\rm in}\|+t\|\bb{b}\|\bigr)
\le C(A)g\|\bb{x}(T)\|,\qquad 0\le t\le T.
\end{equation}
Since $h\|\bb{b}\|\le g\|\bb{x}(T)\|/m$, substituting \eqref{eq:intro-growth-comparison} into \eqref{eq:krovi-all-node-error} and applying \eqref{eq:order-choice} gives
\begin{equation}\label{eq:general-history-error}
\max_{0\le i\le m}\|\bb{x}_{i,h}-\bb{x}_{i,0}\|
\le\frac{(m+1)\e^3 C(A)g}{(k+1)!}\|\bb{x}(T)\|
\le\frac{\epsilon}{16}\|\bb{x}(T)\|.
\end{equation}
Since $C(A)g\ge1$, \eqref{eq:intro-growth-comparison} and \eqref{eq:general-history-error} imply $\|\bb{x}_{i,0}\|\le2C(A)g\|\bb{x}(T)\|$ for $0\le i<m$. Using $\|Ah\|\le1$ and the bound on $h\|\bb b\|$ in \eqref{eq:geometric-coordinate}, we obtain $\|\bb{x}_{i,j}\|\le3C(A)g\|\bb{x}(T)\|2^j/j!$ for $1\le j\le k$. Summing the squared norms gives
\begin{equation}\label{eq:history-energy}
\begin{aligned}
\sum_{i=0}^{m-1}\sum_{j=0}^{k}\|\bb{x}_{i,j}\|^2
&\le m C(A)^2g^2\|\bb{x}(T)\|^2
    \biggl(4+9\sum_{j=1}^k\frac{4^j}{(j!)^2}\biggr)\\
&\le \bigl(25c_0^2-21\bigr)m C(A)^2g^2\|\bb{x}(T)\|^2,
\end{aligned}
\end{equation}
where the last inequality uses $4+9(c_0^2-1)=9c_0^2-5\le25c_0^2-21$.

Using \eqref{eq:gain-chain}, \eqref{eq:history-energy}, \eqref{eq:gain-length}, and $\|\bb{x}_{m,0}\|\ge\|\bb{x}(T)\|/2$, we obtain
\[
\begin{aligned}
\frac{\sum_{i=0}^{m-1}\sum_{j=0}^k\|\bb{x}_{i,j}\|^2}{\|\bb{x}_{m,L}\|^2}
&\le\frac{4(25c_0^2-21)m C(A)^2g^2}{4^L}\le\frac14,\\
\frac{\sum_{\ell=0}^L\|\bb{x}_{m,\ell}\|^2}{\|\bb{x}_{m,L}\|^2}
&=\sum_{r=0}^L4^{-r}<\frac43.
\end{aligned}
\]
Adding the two contributions and taking the reciprocal gives the recovery probability for the exact state,
\begin{equation}\label{eq:total-success}
p_{\mathrm{succ}}:=\frac{\|\bb{x}_{m,L}\|^2}{\|\bb{X}\|^2}
\ge\Bigl(\frac14+\frac43\Bigr)^{-1}=\frac{12}{19}.
\end{equation}

For the approximate state $\ket{\Psi}$, let $\bb z=(\bra1\otimes\bra d\otimes I_N)\ket{\Psi}$ denote the unnormalized vector for outcome $(1,d)$. Since projection cannot increase the error, \eqref{eq:total-success} gives
\begin{equation}\label{eq:accepted-terminal}
\bigl\|\bb{z}-\sqrt{p_{\mathrm{succ}}}\ket{\bb{x}_{m,0}}\bigr\|\le\eta,\qquad \|\bb{z}\|\ge\sqrt{p_{\mathrm{succ}}}-\eta\ge\sqrt{\frac{12}{19}}-\frac1{128}>\frac34.
\end{equation}
Thus recovery succeeds with probability $\|\bb{z}\|^2>9/16$.

Conditioned on this outcome, $\ket{\bb{x}_T}=\bb{z}/\|\bb{z}\|$. Applying the normalization inequality from the proof of Theorem~\ref{thm:solution-error} to \eqref{eq:accepted-terminal} yields
\begin{equation}\label{eq:normalized-projection}
\bigl\|\ket{\bb{x}_T}-\ket{\bb{x}_{m,0}}\bigr\|\le\frac{2\eta}{\sqrt{p_{\mathrm{succ}}}}.
\end{equation}
Combining \eqref{eq:normalized-projection} with the Taylor error bound \eqref{eq:taylor-state-error} for $\delta=\epsilon/8$, the probability bound \eqref{eq:total-success}, and $\eta\le\epsilon/64$ gives
\begin{equation}\label{eq:final-query-error}
\bigl\|\ket{\bb{x}_T}-\ket{\bb{x}(T)}\bigr\|
\le\frac{2\eta}{\sqrt{p_{\mathrm{succ}}}}+\frac{\epsilon}{8}
<\epsilon.
\end{equation}
\end{proof}

\subsection{Proof of the main result}\label{sec:final-queries}

\begin{proof}[Proof of Theorem~\ref{thm:complexity}]
The constructions in Section~\ref{sec:quantum-implementation} and the estimate \eqref{eq:solution-norm-estimate} allow us to apply Assumption~\ref{ass:qlsa} to the dilated system. With $\eta=\epsilon/128$, Lemma~\ref{lem:terminal-recovery} gives the error bound \eqref{eq:final-query-error} and a recovery probability of at least $9/16$ conditional on solver success.

Let $p_0>0$ be the lower bound on the solver's success probability. Each trial succeeds with probability at least $9p_0/16$, which is a constant. We repeat the procedure a constant number of times to obtain constant overall success probability. The repetition factor is absorbed into the query bounds. On every successful trial, Lemma~\ref{lem:terminal-recovery} gives a state satisfying \eqref{eq:final-query-error}.

Since $\alpha_AT\ge1$, we have $m=\mathcal O(\alpha_AT)$. Substituting the bounds on $\kappa$ and $\kappa/s$ from Lemma~\ref{lem:solution-norm-estimate} into the query estimates in Assumption~\ref{ass:qlsa} gives
\begin{equation}\label{eq:qlsa-query-bounds}
\kappa\log\frac1\eta=\mathcal O\!\biggl(C(A)^2g\alpha_AT\log\frac1\epsilon\biggr),
\qquad \kappa/s=\mathcal O(C(A)g).
\end{equation}
Each call to $U_B$ uses at most two queries to $U_A$, and each preparation of the right-hand side uses at most one query to each of $O_x$ and $O_b$. These counts also hold for inverse and controlled calls. Since the repetition count is a fixed constant, \eqref{eq:qlsa-query-bounds} implies \eqref{eq:final-complexity}.
\end{proof}

\begin{remark*}[Additional gate count]
We count the additional single-qubit and two-qubit gates needed to implement the two oracles supplied to the QLSA. We treat arbitrary single-qubit rotations as elementary gates and exclude gates internal to the QLSA and the input oracles $U_A$, $O_x$, and $O_b$.

By Section~\ref{sec:quantum-implementation}, a call to $U_B$ requires $\mathcal O(k+q)$ additional gates, and preparing the right-hand side requires $\mathcal O(q)$. Taking adjoints or adding a control changes these costs by at most a constant factor. Since $s\ge1$, \eqref{eq:qlsa-query-bounds} gives a total over all trials of
\begin{equation}\label{eq:oracle-gate-count}
\mathcal O\!\left((k+q)\kappa\log\frac1\eta+q\frac{\kappa}{s}\right)
=\mathcal O\!\left((k+q)C(A)^2g\alpha_AT\log\frac1\epsilon\right).
\end{equation}
Recovery requires only computational-basis measurements and a classical comparison.

The index register has $q=\lceil\log_2(m(k+1)+L+1)\rceil$ qubits. By \eqref{eq:gain-length} and \eqref{eq:order-choice},
\[
L=\mathcal O\!\bigl(\log(C(A)g\sqrt m)\bigr)
=\mathcal O\!\bigl((k+1)\log(k+1)\bigr).
\]
Hence $q=\Theta(\log(m(k+1)))$ and $k+q=\mathcal O(k+\log(\alpha_AT))$. By the minimality of $k_0$ in \eqref{eq:binary-order-choice},
\[
k_0!<\frac{64m\e^3 C(A)g}{\epsilon}\le(k_0+1)!.
\]
Stirling's formula, $k_0\le k\le2k_0$, and $m=\lceil\alpha_AT\rceil$ give
\[
k=\mathcal O\!\left(\frac{\log(C(A)g\alpha_AT/\epsilon)}
{\log\log(C(A)g\alpha_AT/\epsilon)}\right).
\]
Substituting these estimates into \eqref{eq:oracle-gate-count} gives the bound
\begin{equation}\label{eq:final-gates}
\mathcal O\!\left(
C(A)^2g\alpha_AT\log\frac1\epsilon
\left[\log(\alpha_AT)+
\frac{\log(C(A)g\alpha_AT/\epsilon)}{\log\log(C(A)g\alpha_AT/\epsilon)}\right]\right).
\end{equation}
For fixed $C(A)$, $g$, and $\alpha_AT$, the bound in \eqref{eq:final-gates} scales as $\mathcal O(\log^2(1/\epsilon)/\log\log(1/\epsilon))$. The extra factor relative to the matrix-query bound comes from the $\mathcal O(k)$ gates used to implement the Taylor coefficients.
\end{remark*}

\begin{remark*}[Equally weighted terminal copies]
Following BCOW~\cite[Section~7]{BerryChilds2017ODE}, we may replace \eqref{eq:gain-chain} by $\bb x_{m,\ell}=\bb x_{m,\ell-1}$ for $1\le\ell\le m$, keeping the Taylor and initial-row scalings unchanged. The inverse of the terminal block matrix now forms partial sums and has norm $\mathcal O(m)$. The estimates in Section~\ref{sec:inverse-norm-estimates} then give $\kappa=\mathcal O(C(A)m)$. By \eqref{eq:history-energy}, projecting the index register of $\ket{\bb X_{\rm pad}}$ onto the uniform superposition of the $m+1$ terminal labels recovers $\ket{\bb x_{m,0}}$ with probability
\[
P=\frac{(m+1)\|\bb x_{m,0}\|^2}{\|\bb X\|^2}
=\Omega\!\left(\frac{1}{C(A)^2g^2}\right).
\]

Suppose that $\widehat s$ satisfying \eqref{eq:solution-norm-estimate} is supplied for this system and that the QLSA and its inverse can be applied coherently. By \eqref{eq:scaled-source-norm} and \eqref{eq:scaled-solution-norm},
\[
s\sqrt P=\frac{\alpha_C\sqrt{m+1}\,\|\bb x_{m,0}\|}{\|\bb F\|}
=\Theta(m/g).
\]
Thus $g$ and $\widehat s$ determine $P$ to within a constant factor. The projection argument in \eqref{eq:normalized-projection} allows us to take $\eta=\Theta(\epsilon/(C(A)g))$. With $\mathcal O(P^{-1/2})$ rounds of amplitude amplification, we obtain
\[
Q_A=\mathcal O\!\biggl(C(A)^2g\alpha_AT\log\frac{C(A)g}{\epsilon}\biggr),
\qquad Q_x,Q_b=\mathcal O\!\biggl(\frac{\kappa}{s\sqrt P}\biggr)=\mathcal O(C(A)g).
\]
With the weights in \eqref{eq:gain-chain}, we can compute $\widehat s$ from the given inputs, take $\eta=\Theta(\epsilon)$, and recover the final state without amplitude amplification.
\end{remark*}

\subsection{Linear dependence of the matrix-query bound on \texorpdfstring{$C(A)$}{C(A)}}\label{sec:solution-growth}

Up to logarithmic factors, the matrix-query bounds in our analysis of the BCOW algorithm~\cite[Theorem~3.3]{dong2024investigation} and in Krovi's analysis~\cite[Theorem~7]{KroviODE} are linear in $C(A)$. The original BCOW analysis~\cite[Theorem~9]{BerryChilds2017ODE} uses the condition number $\kappa_V=\|V\|\|V^{-1}\|$ of the eigenvector matrix in $A=VDV^{-1}$.

The extra factor of $C(A)$ in \eqref{eq:final-complexity} comes from the choice of norm ratio. BCOW and Krovi use $g$ for the ratio of the maximum solution norm to the final solution norm. We write $g_{\max}$ for this ratio. By \eqref{eq:exact-solution} and \eqref{eq:source-ratio},
\begin{equation}\label{eq:solution-growth-ratio}
g_{\max}:=\frac{\max_{0\le t\le T}\|\bb x(t)\|}{\|\bb x(T)\|},\qquad
1\le g_{\max}\le C(A)\rho\le C(A)g.
\end{equation}
Our $g$ estimates the ratio $\rho$ in \eqref{eq:source-ratio}, denoted by $\beta$ in BCOW. One factor of $C(A)$ in \eqref{eq:final-complexity} comes from the inverse-norm bound in Lemma~\ref{lem:initial-scaled-inverse}. The other enters through the terminal weight $2^L$ in \eqref{eq:gain-length}, where we bound $g_{\max}$ by $C(A)g$.

Suppose we are also given a constant-factor upper bound on $g_{\max}$. We use it to choose $L$ directly, keeping $m$, $h$, and $k$ as in Section~\ref{sec:quantum-implementation}.

By \eqref{eq:general-history-error}, $\|\bb x_{i,0}\|\le2g_{\max}\|\bb x(T)\|$ for $0\le i\le m$. To bound the auxiliary vectors in terms of $g_{\max}$, we also need to control $h\|\bb b\|$. The series in \eqref{eq:exact-propagators} and $\|Ah\|\le1$ give $\|S(Ah)-hI_N\|\le h(\e-2)$. Hence
\[
(3-\e)h\|\bb b\|\le\|S(Ah)\bb b\|
=\|\bb x(h)-\e^{Ah}\bb x_{\rm in}\|
\le(1+\e)g_{\max}\|\bb x(T)\|.
\]
Since $2+(1+\e)/(3-\e)<16$, \eqref{eq:geometric-coordinate} implies $\|\bb x_{i,j}\|\le16g_{\max}\|\bb x(T)\|2^j/j!$ for $1\le j\le k$. Summing over the preceding time steps gives
\begin{equation}\label{eq:history-energy-gmax}
\sum_{i=0}^{m-1}\sum_{j=0}^k\|\bb x_{i,j}\|^2
\le256c_0^2m g_{\max}^2\|\bb x(T)\|^2.
\end{equation}

To choose the terminal weight $2^L$ in \eqref{eq:gain-chain}, we multiply the supplied upper bound on $g_{\max}$ by $64c_0\sqrt m$ and round up to a power of two. Thus
\[
2^L\ge64c_0g_{\max}\sqrt m,\qquad 2^L=\Theta(g_{\max}\sqrt m).
\]
Since $\|\bb x_{m,L}\|^2\ge4^{L-1}\|\bb x(T)\|^2$, the sum in \eqref{eq:history-energy-gmax} is at most $\|\bb x_{m,L}\|^2/4$. The recovery argument in Lemma~\ref{lem:terminal-recovery} therefore applies without change. Also, $2^L>40\sqrt m$, so \eqref{eq:initial-scaled-inverse} still holds. Substituting the new terminal weight into \eqref{eq:solver-inverse-norm-bound} and \eqref{eq:source-query-bound} gives
\[
\kappa=\mathcal O(C(A)g_{\max} m),\qquad \kappa/s=\mathcal O(C(A)g).
\]
The factor $2^L$ cancels in $\kappa/s$. The remaining factor $\sqrt m\,\|\bb F\|/\|\bb x(T)\|$ depends on the input norms through \eqref{eq:scaled-source-norm}, so we still use $g$ in \eqref{eq:computed-solution-norm-estimate}. With $\eta=\epsilon/128$, the resulting query bounds are
\begin{equation}\label{eq:solution-growth-queries}
Q_A=\mathcal O\!\biggl(C(A)g_{\max}\alpha_AT\log\frac1\epsilon\biggr),\qquad
Q_x,Q_b=\mathcal O(C(A)g).
\end{equation}
Thus the additional information about $g_{\max}$ improves the matrix-query bound when $g_{\max}$ is much smaller than $C(A)g$. Using $C(A)g$ in place of the supplied bound on $g_{\max}$ recovers \eqref{eq:final-complexity}.

\section{Numerical example}\label{sec:numerical}

We use a pair of coupled modes with equal damping rates to examine the accuracy of the Taylor approximation and the effect of rescaling on the condition number. The system and its exact solution are
\begin{equation}\label{eq:cavity-example}
A=\begin{bmatrix}-1/2&-\i\\-\i&-1/2\end{bmatrix},\qquad \bb x_{\rm in}=\begin{bmatrix}1\\0\end{bmatrix},\qquad \bb b=\bb0,\qquad \bb x(t)=\e^{-t/2}\begin{bmatrix}\cos t\\-\i\sin t\end{bmatrix}.
\end{equation}
Since $A+A^\dagger=-I_2$, we have $\|\e^{At}\|=\|\bb x(t)\|=\e^{-t/2}$. We take $T=10$, $C(A)=1$, $\alpha_A=\|A\|=\sqrt{5}/2$, and $g=\rho=\e^5$.

\begin{figure}[htbp]
\centering
\includegraphics[width=\linewidth]{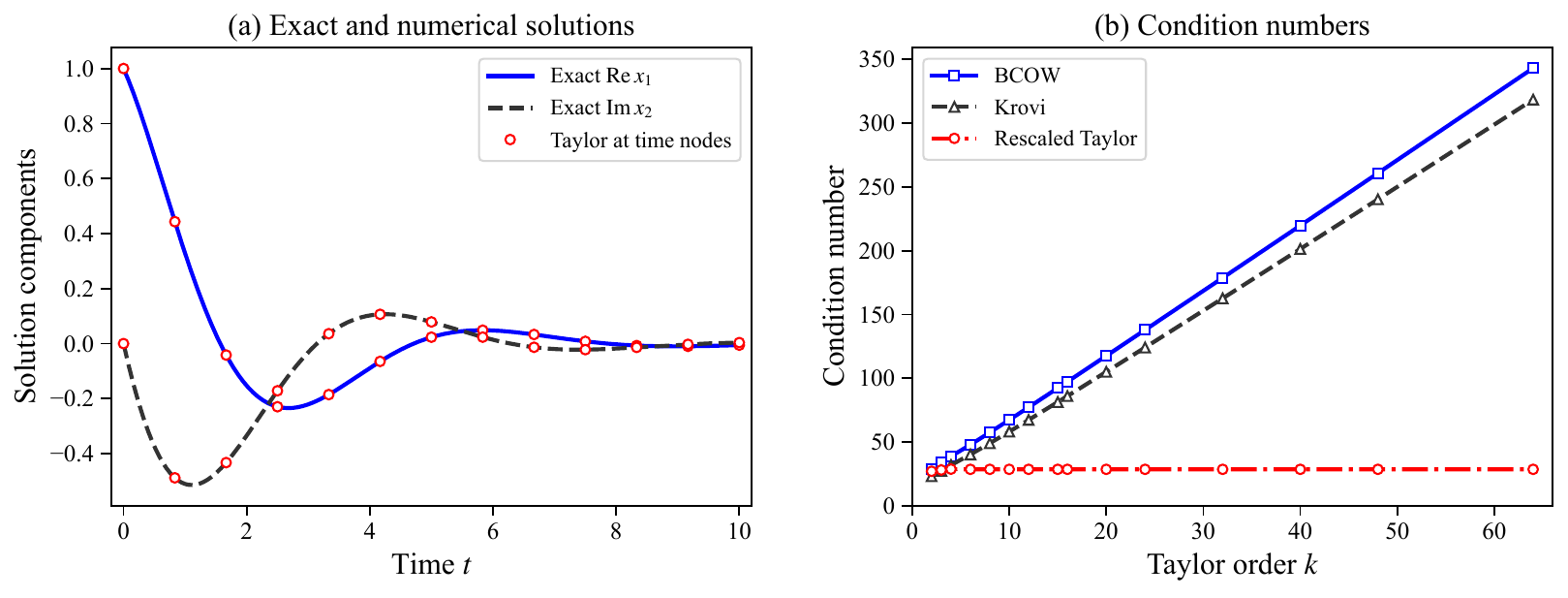}
\caption{Coupled modes in \eqref{eq:cavity-example} with $T=10$ and $m=12$. (a) Exact values of $\operatorname{Re}x_1(t)$ and $\operatorname{Im}x_2(t)$ (curves) and Taylor approximations at the time nodes (circles) for $k=15$. (b) Condition numbers versus Taylor order $k$ with $p=12$ equally weighted terminal copies in all three systems.}
\label{fig:cavity-comparison}
\end{figure}

For $\epsilon=10^{-6}$, the choices in \eqref{eq:step-choice}, \eqref{eq:binary-order-choice}, and \eqref{eq:gain-length} give $m=12$, $k=15$, and $L=16$. We solve \eqref{eq:encoded-system} classically and compare $\bb x_{i,0}$ with $\bb x(ih)$ in Fig.~\ref{fig:cavity-comparison}(a). The maximum absolute error over the time nodes is
\[
\max_{0\le i\le m}\|\bb x_{i,0}-\bb x(ih)\|\approx 2.0\times10^{-14}.
\]
This measures the error in the unnormalized solution before quantum state preparation.

Fig.~\ref{fig:cavity-comparison}(b) compares the condition numbers of the BCOW matrix~\cite{BerryChilds2017ODE}, the Krovi matrix~\cite[Eq.~(4.8)]{KroviODE}, and the rescaled Taylor matrix for selected orders $2\le k\le64$. To isolate the effect of rescaling the Taylor terms, we leave the initial row unscaled and append $p=m=12$ equally weighted copies of the final approximation in all three systems. We denote the resulting rescaled Taylor matrix by $C_{m,k,p}^{(1)}(Ah)$. It is obtained from \eqref{eq:coefficient-matrix} by setting $L=p$ and replacing the terminal recurrence \eqref{eq:gain-chain} by $\bb x_{m,\ell}=\bb x_{m,\ell-1}$ for $1\le\ell\le p$.

As $k$ increases from $6$ to $64$, the BCOW condition number rises from $47.92$ to $343.14$, and the Krovi condition number rises from $40.23$ to $318.43$. For the rescaled Taylor matrix, the condition number $\kappa(C_{m,k,p}^{(1)}(Ah))$ is $28.64$ at every sampled order in this range when rounded to two decimal places. This behavior is consistent with the analysis in Section~\ref{sec:inverse-norm-estimates}, where the condition-number bound does not grow with $k$.

\section{Conclusions}\label{sec:conclusion}
For any fixed Taylor order $k$, the rescaled linear system gives the same approximation at every time step as the original BCOW algorithm. Both the condition number and the block-encoding normalization of the rescaled system admit bounds independent of $k$. Weighting copies of the final approximation allows us to recover the final state by direct measurement with constant probability, so it suffices to solve the linear system to an accuracy proportional to $\epsilon$. Scaling the initial equation removes the factor $\sqrt m$ from the state-preparation query bound.

Under Assumption~\ref{ass:qlsa}, the reduction preserves the optimal precision dependence of the QLSA for both matrix and state-preparation queries. The matrix-query bound is $\mathcal O(C(A)^2g\alpha_AT\log(1/\epsilon))$, while $Q_x,Q_b=\mathcal O(C(A)g)$ are independent of $\epsilon$. The quadratic dependence on $C(A)$ arises in part from the estimate $g_{\max}\le C(A)g$ used to choose the terminal weights. If a constant-factor upper bound on $g_{\max}$ is available, we can replace $C(A)^2g$ by $C(A)g_{\max}$ in the bound on $Q_A$. The bounds on $Q_x$ and $Q_b$ remain unchanged.

In future work, we plan to combine our algorithm with methods that transform linear ODEs with time-dependent coefficients into autonomous systems in a higher-dimensional space.

\bibliographystyle{unsrturl}
\bibliography{Refs}

\appendix

\section{\texorpdfstring{Block-encoding of $C$}{Block-encoding of C}}\label{app:block-encoding}
\begin{proof}[Proof of Lemma~\ref{lem:block-encode-C}]
We first construct a block-encoding of $C_{m,k,L}(Ah)$ and then apply the scaling in \eqref{eq:initial-row-scaling} to its first block row. Grouping the unknowns by time step gives $m$ diagonal blocks $W$ and a final block $\widetilde W$ for $\bb x_{m,0},\ldots,\bb x_{m,L}$. Thus
\begin{equation}
C_{m,k,L}(Ah)=\begin{bmatrix} W&O&\cdots&O&O\\ E&W&\ddots&\vdots&\vdots\\ O&\ddots&\ddots&O&\vdots\\ \vdots&\ddots&E&W&O\\ O&\cdots&O&\widetilde E&\widetilde W \end{bmatrix},
\end{equation}
where
\[
\begin{aligned} W&=\begin{bmatrix} I&&&\\ -2Ah&I&&\\ &\ddots&\ddots&\\ &&-2Ah/k&I \end{bmatrix}, & E&=-\begin{bmatrix} I&2^{-1}I&\cdots&2^{-k}I\\ O&O&\cdots&O\\ \vdots&\vdots&&\vdots\\ O&O&\cdots&O \end{bmatrix},\\[4pt] \widetilde W&=\begin{bmatrix} I&&&\\ -2I&I&&\\ &\ddots&\ddots&\\ &&-2I&I \end{bmatrix}, & \widetilde E&=-\begin{bmatrix} I&2^{-1}I&\cdots&2^{-k}I\\ O&O&\cdots&O\\ \vdots&\vdots&&\vdots\\ O&O&\cdots&O \end{bmatrix}. \end{aligned}
\]
Here $W,E\in\mathbb C^{(k+1)N\times(k+1)N}$, $\widetilde W\in\mathbb C^{(L+1)N\times(L+1)N}$, and $\widetilde E\in\mathbb C^{(L+1)N\times(k+1)N}$. Within the displayed blocks, each $I$ denotes $I_N$.

As in \eqref{eq:normalized-system-parameters}, we extend the coefficient matrix by the identity on the $N_{\rm pad}=(2^q-d-1)N$ unused coordinates. Recall that $d=m(k+1)+L$, $q=\lceil\log_2(d+1)\rceil$, and $k+1=2^r$. The first $q-r$ index qubits store $i$ and the last $r$ store $j$, so
\[
\ket{i(k+1)+j}=\ket{i}\otimes\ket{j},\qquad 0\le i<2^{q-r},\quad 0\le j\le k.
\]
We order the registers as ancilla, index, and value, and write $\ket{\psi}$ for a normalized state of the $n$-qubit value register. The circuits omit work qubits, which start and end in $\ket0$. A gate acts as the identity on any intervening registers outside its specified action.

To block-encode $C_{m,k,L}(Ah)$, write
\begin{equation}\label{eq:coefficient-decomposition}
C_{m,k,L}(Ah)=I_{(d+1)N}-C_2-C_3-C_4,
\end{equation}
where
\begin{align}
C_2&=\diag(I_{(k+1)N}-W,\cdots,I_{(k+1)N}-W,O),\label{eq:taylor-recurrence-term}\\ C_3&=-\begin{bmatrix} O&O&\cdots&O&O\\ E&O&\ddots&\vdots&\vdots\\ O&\ddots&\ddots&O&\vdots\\ \vdots&\ddots&E&O&O\\ O&\cdots&O&\widetilde E&O \end{bmatrix},\\ C_4&=\diag(O,\cdots,O,I_{(L+1)N}-\widetilde W).\label{eq:terminal-shift-term}
\end{align}
We extend $C_2,C_3,C_4$ by zero on unused indices. The three terms implement the Taylor recurrence, the update between time steps, and the terminal copies, respectively. We encode them separately and combine them with the identity using a linear combination of unitaries (LCU).

\begin{itemize}
\item \textbf{Block-encoding of $C_2$.} The diagonal block $W$ can be written as
\[
\begin{aligned} J_k&=\begin{bmatrix} 0&&&\\ 1&0&&\\ &\ddots&\ddots&\\ &&1&0 \end{bmatrix},\qquad D_k=\diag(0,1,1/2,\cdots,1/k),\\ W&=I_{(k+1)N}-2hD_kJ_k\otimes A. \end{aligned}
\]
The shift $J_k$ increments $j$ for $0\le j<k$. To restrict it to the first $m$ time steps, define
\[
P_T=\sum_{i=0}^{m-1}\sum_{j=0}^{k-1}\ket{i(k+1)+j}\bra{i(k+1)+j}.
\]
On $s$ qubits, let $\mathrm{ADD}_s\ket{z}=\ket{(z+1)\bmod 2^s}$. For a projector $P$ onto allowed computational basis indices, use one ancilla qubit and define
\begin{equation}\label{eq:projector-mask}
\begin{aligned} U_P&=I\otimes P+X\otimes(I^{\otimes q}-P),\\ (\bra0_a\otimes I^{\otimes q})U_P(\ket0_a\otimes I^{\otimes q})&=P. \end{aligned}
\end{equation}
To implement $U_P$, compute the index test, apply a Pauli $X$ gate to the ancilla when the index is outside the support of $P$, and uncompute the test. Applying $U_{P_T}$ with ancilla $a_1$ and then incrementing the lower $r$ qubits gives $U_J=(I\otimes I^{\otimes(q-r)}\otimes\mathrm{ADD}_r)U_{P_T}$. On a basis state,
\[
U_J(\ket{0}_{a_1}\otimes\ket{i}\otimes\ket{j})=
\begin{cases}
\ket{0}_{a_1}\otimes\ket{i}\otimes\ket{j+1}, & i<m,\ j<k,\\
\ket{1}_{a_1}\otimes\ket{i}\otimes\ket{(j+1)\bmod(k+1)}, & \text{otherwise}.
\end{cases}
\]
Taking the zero-ancilla block gives the shift in \eqref{eq:taylor-recurrence-term},
\begin{equation}
(\bra{0}_{a_1}\otimes I^{\otimes q})U_J(\ket{0}_{a_1}\otimes I^{\otimes q})
=\sum_{i=0}^{m-1}\ket{i}\bra{i}\otimes J_k.
\end{equation}

To implement $D_k$, we use the updated index $j$ to rotate a second ancilla $a_2$. With $R_y(2\theta)\ket{0}=\cos\theta\ket{0}+\sin\theta\ket{1}$, the required action is
\[
U_R(\ket{0}_{a_2}\otimes\ket{i}\otimes\ket{j})=
\begin{cases}
\bigl(j^{-1}\ket{0}_{a_2}+\sqrt{1-j^{-2}}\ket{1}_{a_2}\bigr)\otimes\ket{i}\otimes\ket{j},
& i<m,\ 1\le j\le k,\\
\ket{1}_{a_2}\otimes\ket{i}\otimes\ket{j}, & \text{otherwise}.
\end{cases}
\]
Taking the zero-ancilla block gives
\begin{equation}\label{eq:reciprocal-rotation}
(\bra0_{a_2}\otimes I^{\otimes q})U_R(\ket0_{a_2}\otimes I^{\otimes q}) =\sum_{i=0}^{m-1}\sum_{j=1}^k\frac1j\ket{i(k+1)+j}\bra{i(k+1)+j}.
\end{equation}
We first apply $R_y(\pi)$ to $a_2$ and compute the flag $i<m$ from the upper $q-r$ index qubits. When the flag is set, the lower $r$ qubits control a rotation through $2\arccos(1/j)-\pi$ for $1\le j\le k$ and zero for $j=0$. This uniformly controlled rotation costs $\mathcal O(k)$ gates~\cite{Mottonen2004Quantum}. The index is unchanged, so we can uncompute the flag.

The encoded block of $U_RU_J$ is
\begin{equation}\label{eq:taylor-product-block}
(\bra{00}\otimes I^{\otimes q})U_RU_J(\ket{00}\otimes I^{\otimes q}) =\sum_{i=0}^{m-1}\sum_{j=1}^k\frac1j \ket{i(k+1)+j}\bra{i(k+1)+j-1}.
\end{equation}
Each factor in \eqref{eq:taylor-product-block} leaves the other ancilla qubit unchanged, so the encoded blocks multiply. Combining this index unitary with $U_A$ on the value register and its ancilla gives a unitary $U_T$ satisfying
\begin{equation}
(\bra{0^{m_A+2}}\otimes I^{\otimes(q+n)})U_T (\ket{0^{m_A+2}}\otimes I^{\otimes(q+n)}) =\frac{C_2}{2\alpha_Ah}.
\end{equation}

The circuit is shown in Fig.~\ref{fig:taylor-block-encoding}.
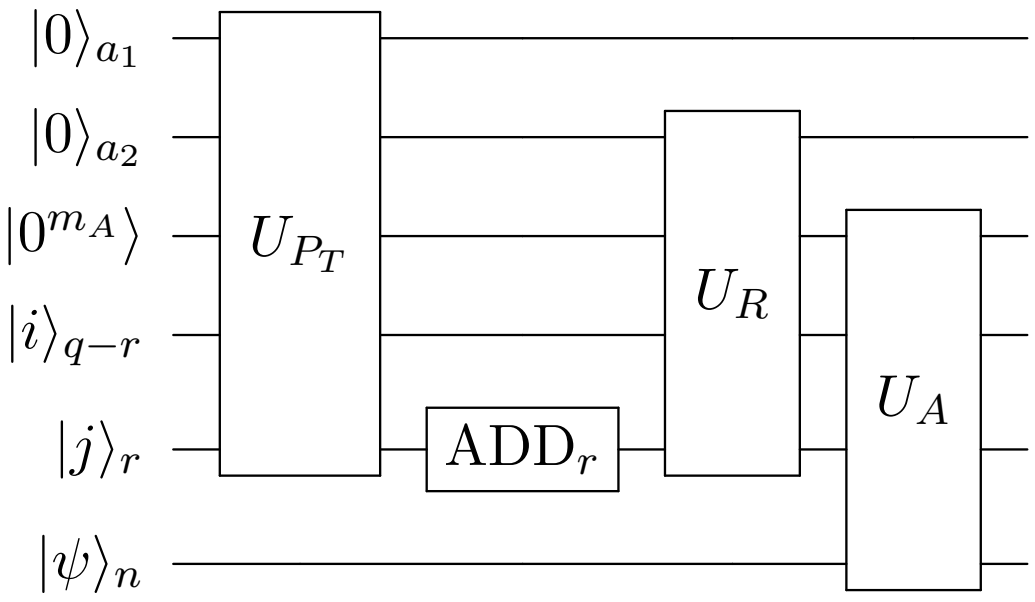
\begin{figure}[htbp]
\centering
\[
\Qcircuit @C=.8em @R=.8em{ \lstick{\ket0_{a_1}}&\multigate{4}{U_{P_T}}&\qw&\qw&\qw&\qw\\ \lstick{\ket0_{a_2}}&\ghost{U_{P_T}}&\qw&\multigate{3}{U_R}&\qw&\qw\\ \lstick{\ket{0^{m_A}}}&\ghost{U_{P_T}}&\qw&\ghost{U_R}&\multigate{3}{U_A}&\qw\\ \lstick{\ket i_{q-r}}&\ghost{U_{P_T}}&\qw&\ghost{U_R}&\ghost{U_A}&\qw\\ \lstick{\ket j_r}&\ghost{U_{P_T}}&\gate{\mathrm{ADD}_r}&\ghost{U_R}&\ghost{U_A}&\qw\\ \lstick{\ket\psi_n}&\qw&\qw&\qw&\ghost{U_A}&\qw }
\]
\caption{Block-encoding $U_T$ of $C_2/(2\alpha_Ah)$.}
\label{fig:taylor-block-encoding}
\end{figure}

\item \textbf{Block-encoding of $C_3$.} Using $s_k$ to normalize the weights $2^{-j}$, we prepare
\begin{equation}\label{eq:geometric-index-state}
U_0\ket{0^r}=\frac1{s_k}\sum_{j=0}^k2^{-j}\ket{j}.
\end{equation}
The geometric weights factor over the bits of $j$. Indeed, writing $j=\sum_{a=0}^{r-1}j_a2^a$ gives $2^{-j}=\prod_{a=0}^{r-1}(2^{-2^a})^{j_a}$ and $s_k^2=\prod_{a=0}^{r-1}(1+4^{-2^a})$. We therefore need only one rotation per qubit. Let $\theta_a=\arctan(2^{-2^a})$ for $0\le a<r$. With the most significant bit first, set
\begin{equation}\label{eq:geometric-preparation}
U_0=R_y(2\theta_{r-1})\otimes\cdots\otimes R_y(2\theta_0).
\end{equation}

By \eqref{eq:rescaled-connection} and \eqref{eq:geometric-index-state},
\begin{equation}
-\frac{E}{s_k}=\bigl(\ket{0^r}\bra{0^r}U_0^\dagger\bigr)\otimes I_N.
\end{equation}
To use the same preparation at every time step, define
\[
U_2=\sum_{i=0}^{m-1}\ket{i}\bra{i}\otimes U_0+\sum_{i=m}^{2^{q-r}-1}\ket{i}\bra{i}\otimes I^{\otimes r}.
\]
Compute the flag $i<m$ from the upper $q-r$ qubits, use it to control $U_0$ on the lower $r$ qubits, and uncompute the flag.

After $U_2^\dagger$, the projector $P_0=\sum_{i=0}^{m-1}\ket{i(k+1)}\bra{i(k+1)}$ selects $j=0$ for $i<m$. Increment $i$ on the upper $q-r$ qubits using
\begin{equation}
\Sigma=\mathrm{ADD}_{q-r}\otimes I^{\otimes r},\qquad
\Sigma(\ket{i}\otimes\ket{j})=\ket{(i+1)\bmod 2^{q-r}}\otimes\ket{j}.
\end{equation}
By \eqref{eq:geometric-index-state}, $\bra{0^r}U_0^\dagger\ket{j}=2^{-j}/s_k$. Since $2^q\ge d+1>m2^r$, the increment sends each $i<m$ to $i+1$ without wraparound. Thus
\begin{equation}\label{eq:connection-factorization}
\Sigma P_0U_2^\dagger(\ket{i}\otimes\ket{j})=
\begin{cases}
\dfrac{2^{-j}}{s_k}\ket{i+1}\otimes\ket{0^r}, & i<m,\\
\bb{0}, & i\ge m.
\end{cases}
\end{equation}
For $i=m-1$, the output index is $m(k+1)$, the index of $\bb x_{m,0}$.

With one ancilla qubit, set
\begin{equation}
U_E=(I\otimes\Sigma) U_{P_0}(I\otimes U_2^\dagger)\otimes I^{\otimes n}.
\end{equation}
By \eqref{eq:projector-mask} and \eqref{eq:connection-factorization}, the zero-ancilla block of $U_E$ is $\Sigma P_0U_2^\dagger\otimes I^{\otimes n}=C_3/s_k$. The circuit is shown in Fig.~\ref{fig:connection-block-encoding}(a).

\item \textbf{Block-encoding of $C_4$.} Let $P_L=\sum_{\ell=m(k+1)}^{m(k+1)+L-1}\ket\ell\bra\ell$. Using \eqref{eq:projector-mask}, define
\begin{equation}
\begin{aligned} U_3&=\bigl((I\otimes\mathrm{ADD}_q)U_{P_L}\bigr)\otimes I^{\otimes n},\\ (\bra0_a\otimes I^{\otimes(q+n)})U_3(\ket0_a\otimes I^{\otimes(q+n)}) &=\mathrm{ADD}_qP_L\otimes I^{\otimes n}=\frac{C_4}{2}. \end{aligned}
\end{equation}
The increment on the full index register gives
\[
\mathrm{ADD}_qP_L\ket{\ell}=
\begin{cases}
\ket{\ell+1}, & m(k+1)\le\ell<d,\\
\bb{0}, & \text{otherwise}.
\end{cases}
\]
For each selected index, $\ell+1\le d<2^q$, so $\mathrm{ADD}_qP_L$ implements the shift in \eqref{eq:terminal-shift-term} on the index register without wraparound.

The circuit for $U_3$ is shown in Fig.~\ref{fig:connection-block-encoding}(b).
\begin{figure}[htbp]
\centering
\begin{minipage}[b]{.56\linewidth}
\centering
\[
\Qcircuit @C=.7em @R=.8em{ \lstick{\ket0_a}&\qw&\multigate{2}{U_{P_0}}&\qw&\qw\\ \lstick{\ket i_{q-r}}&\multigate{1}{U_2^\dagger}&\ghost{U_{P_0}}&\gate{\mathrm{ADD}_{q-r}}&\qw\\ \lstick{\ket j_r}&\ghost{U_2^\dagger}&\ghost{U_{P_0}}&\qw&\qw\\ \lstick{\ket\psi_n}&\qw&\qw&\qw&\qw }
\]
\small (a) $U_E$
\end{minipage}\hfill
\begin{minipage}[b]{.40\linewidth}
\centering
\[
\Qcircuit @C=.7em @R=.8em{ \lstick{\ket0_a}&\multigate{1}{U_{P_L}}&\qw&\qw\\ \lstick{\ket\ell_q}&\ghost{U_{P_L}}&\gate{\mathrm{ADD}_q}&\qw\\ \lstick{\ket\psi_n}&\qw&\qw&\qw }
\]
\small (b) $U_3$
\end{minipage}
\caption{Block-encodings of (a) $C_3/s_k$ and (b) $C_4/2$.}
\label{fig:connection-block-encoding}
\end{figure}
\end{itemize}

We now combine the three encodings with the identity. Padding $U_T$, $U_E$, and $U_3$ with identity gates allows all three to act on the same $m_A+2$ ancilla qubits. On a two-qubit selection register, prepare
\begin{equation}\label{eq:coefficient-state}
\operatorname{PREP}\ket{00}= \frac{\ket{00}+\sqrt{2\alpha_Ah}\ket{01} +\sqrt{s_k}\ket{10}+\sqrt2\ket{11}} {\sqrt{3+2\alpha_Ah+s_k}}.
\end{equation}
Let $I$ act on all registers except the two selection qubits. The signs in \eqref{eq:coefficient-decomposition} give the selection unitary and the resulting encoding
\begin{equation}\label{eq:coefficient-lcu}
\begin{aligned} \operatorname{SELECT} &=\ket{00}\bra{00}\otimes I-\ket{01}\bra{01}\otimes U_T\\ &\quad{}-\ket{10}\bra{10}\otimes U_E -\ket{11}\bra{11}\otimes U_3,\\ U&=(\operatorname{PREP}^\dagger\otimes I) \operatorname{SELECT}(\operatorname{PREP}\otimes I). \end{aligned}
\end{equation}
The negative signs in \eqref{eq:coefficient-lcu} are implemented on the selection register by
\[
(Z\otimes Z)\,\mathrm{CZ}=\diag(1,-1,-1,-1).
\]

Combining \eqref{eq:coefficient-state} and \eqref{eq:coefficient-lcu} with \eqref{eq:coefficient-decomposition} and \eqref{eq:coefficient-normalization} gives
\begin{equation}
(\bra{0^{m_A+4}}\otimes I^{\otimes(q+n)})U(\ket{0^{m_A+4}}\otimes I^{\otimes(q+n)})=\frac{C_{m,k,L}(Ah)\oplus I_{N_{\rm pad}}}{\alpha_C}.
\end{equation}
The full circuit is shown in Fig.~\ref{fig:block-encode-C}, with selection qubits $c_1,c_2$.
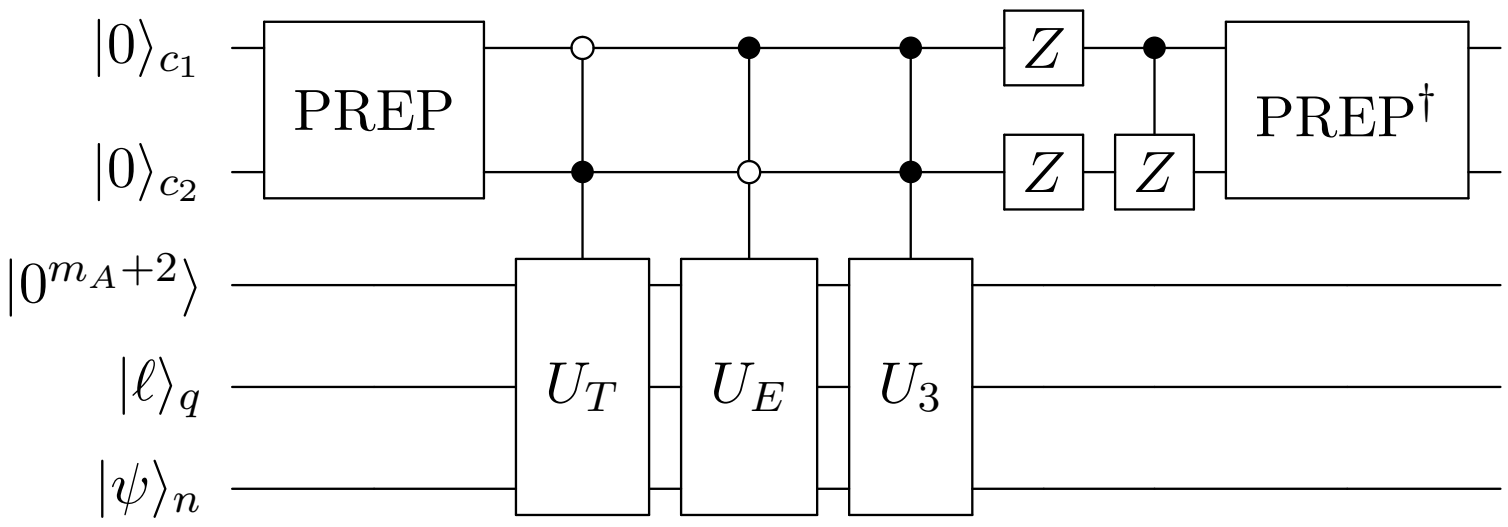
\begin{figure}[htbp]
\centering
\[
\Qcircuit @C=.55em @R=.85em{ \lstick{\ket0_{c_1}}&\multigate{1}{\operatorname{PREP}}&\ctrlo{1}&\ctrl{1}&\ctrl{1}&\gate Z&\ctrl{1}&\multigate{1}{\operatorname{PREP}^\dagger}&\qw\\ \lstick{\ket0_{c_2}}&\ghost{\operatorname{PREP}}&\ctrl{1}&\ctrlo{1}&\ctrl{1}&\gate Z&\gate Z&\ghost{\operatorname{PREP}^\dagger}&\qw\\ \lstick{\ket{0^{m_A+2}}}&\qw&\multigate{2}{U_T}&\multigate{2}{U_E}&\multigate{2}{U_3}&\qw&\qw&\qw&\qw\\ \lstick{\ket\ell_q}&\qw&\ghost{U_T}&\ghost{U_E}&\ghost{U_3}&\qw&\qw&\qw&\qw\\ \lstick{\ket\psi_n}&\qw&\ghost{U_T}&\ghost{U_E}&\ghost{U_3}&\qw&\qw&\qw&\qw }
\]
\caption{LCU block-encoding $U$ of $C_{m,k,L}(Ah)$.}
\label{fig:block-encode-C}
\end{figure}

Only the $U_T$ branch calls $U_A$. We compute the flag $c_1c_2=01$ into one work qubit, use it to control $U_A$, and uncompute the flag. Thus each call to $U$ uses at most one controlled query to $U_A$.

To scale the initial equation, let $V$ apply $R_y(2\arccos(m^{-1/2}))$ to one additional ancilla only when the full index register is in $\ket{0^q}$. With the identity on the value register implicit, the zero-ancilla block acts as
\[
(\bra{0}\otimes I^{\otimes q})V(\ket{0}\otimes\ket{\ell})=
\begin{cases}
m^{-1/2}\ket{0^q}, & \ell=0,\\
\ket{\ell}, & \ell\ne0.
\end{cases}
\]
Applying $V$ after $U$ scales only the row with index $\ell=0$. In particular, rows with Taylor index $j=0$ at later time steps are unchanged. Set $U_C=VU$. Suppressing the identity on the system registers, we obtain
\begin{equation}\label{eq:scaled-coefficient-block}
\bra{0^{m_A+5}}U_C\ket{0^{m_A+5}}=\frac{C\oplus I_{N_{\rm pad}}}{\alpha_C}.
\end{equation}

Let $c_3$ denote the dilation qubit in \eqref{eq:hermitian-extension}. We first apply a Pauli $X$ gate to $c_3$, then apply $U_C$ if $c_3=0$ and $U_C^\dagger$ if $c_3=1$. This implements
\[
U_B=(\ketbra{0}{1})_{c_3}\otimes U_C+(\ketbra{1}{0})_{c_3}\otimes U_C^\dagger.
\]
By \eqref{eq:scaled-coefficient-block}, taking the all-zero block on the $m_A+5$ ancillas of $U_C$ gives
\[
\bra{0^{m_A+5}}U_B\ket{0^{m_A+5}}
=(\ketbra{0}{1})_{c_3}\otimes\bar C+(\ketbra{1}{0})_{c_3}\otimes\bar C^\dagger=B.
\]
Each call to $U_B$ thus uses at most one controlled query to $U_A$ and one to $U_A^\dagger$.

The index comparisons and increments use $\mathcal O(q)$ single-qubit and two-qubit gates by ripple-carry arithmetic and a constant-size decomposition of each Toffoli gate~\cite[Section~4 and Table~1]{Cuccaro2004Adder}. The uniformly controlled rotation in \eqref{eq:reciprocal-rotation} uses $2^r=k+1$ single-qubit rotations and $2^r$ two-qubit gates~\cite{Mottonen2004Quantum}. Conditioning on $i<m$ increases the count by at most a constant factor. The preparation in \eqref{eq:geometric-preparation} uses $r\le q$ rotations. Thus $U_T$ requires $\mathcal O(k+q)$ additional gates, while $U_E$ and $U_3$ each require $\mathcal O(q)$.

The LCU preparation has constant cost, and controlling the branches incurs at most a constant factor. The initial-row scaling uses one more ancilla and $\mathcal O(q)$ gates. In total, $U_C$ uses $m_A+5$ block-encoding ancillas, $\mathcal O(q)$ clean work qubits, and $\mathcal O(k+q)$ additional single-qubit and two-qubit gates outside $U_A$.

\end{proof}

\end{document}